\documentclass[letterpaper, 12pt]{article}

\usepackage{natbib}
\usepackage{booktabs}
\usepackage{placeins}

\usepackage[dvipsnames]{xcolor}
\usepackage{
	amsmath, amsthm, amssymb, mathtools, dsfont, units,       
	graphicx, wrapfig, subfig, float,                         
	listings, color, inconsolata,            
	fancyhdr, hyperref, enumitem, framed ,comment, multirow, appendix
}

\usepackage{algorithm}
\usepackage{algorithmic}
\usepackage[utf8]{inputenc}

\graphicspath{{./}}

\usepackage{authblk} 

\usepackage{newpxtext, newpxmath, inconsolata}
\usepackage[cal=euler,scr=boondoxo,bfscr,frak=pxtx,bb=dsfontserif]{mathalpha}

\usepackage[left=1in, right=1in, top=1.0in, bottom=.9in, headsep=.2in, footskip=0.35in]{geometry}

\usepackage[bottom]{footmisc}

\allowdisplaybreaks

\usepackage[font={it,footnotesize}]{caption}

\hypersetup{colorlinks=true, linkcolor=RoyalBlue, citecolor=RoyalBlue, urlcolor=RoyalBlue}

\usepackage{titlesec}
\titleformat{\section}{\large\bfseries\selectfont}{\thesection\;\;\;}{0em}{}
\titleformat{\subsection}{\normalsize\bfseries\selectfont}{\thesubsection\;\;\;}{0em}{}

\setlist[itemize]{wide=0pt, leftmargin=16pt, labelwidth=10pt, align=left}

\usepackage[subfigure]{tocloft}

\theoremstyle{plain}
\newtheorem{theorem}{Theorem}
\newtheorem{proposition}{Proposition}
\newtheorem{lemma}{Lemma}

\newtheorem{remark}{Remark}
\newtheorem{assumption}{Assumption}
\newtheorem*{notations*}{Notations}

\numberwithin{equation}{section}

\newcommand{\bbr}{\mathbb{R}}

\newcommand{\bfa}{\mathbf{a}}

\newcommand{\bfc}{\mathbf{c}}

\newcommand{\bfv}{\mathbf{v}}

\newcommand{\bfs}{\mathbf{s}}

\newcommand{\bfy}{\mathbf{y}}
\newcommand{\bfz}{\mathbf{z}}
\newcommand{\bfmu}{\boldsymbol{\mu}}
\newcommand{\bfnu}{\boldsymbol{\nu}}
\newcommand{\bfeps}{\boldsymbol{\varepsilon}}
\newcommand{\bfgamma}{\boldsymbol{\gamma}}

\newcommand{\bfGamma}{\boldsymbol{\Gamma}}
\newcommand{\bfLambda}{\boldsymbol{\Lambda}}

\newcommand{\bfA}{\mathbf{A}}
\newcommand{\bfB}{\mathbf{B}}

\newcommand{\bfY}{\mathbf{Y}}

\newcommand{\bfU}{\mathbf{U}}
\newcommand{\bfD}{\mathbf{D}}
\newcommand{\bfV}{\mathbf{V}}

\newcommand{\bfSigma}{\boldsymbol{\Sigma}}
\newcommand{\bfId}{\mathbf{I}}

\newcommand{\bfP}{\mathbf{P}}

\hypersetup{pdftitle={High-dimensional factor and clustering analysis via projected and truncated sample covariance matrix},pdfauthor={Yiming Liu, Long Yu, Peng Zhao, Wang Zhou}}

\title{High-dimensional factor and clustering analysis via projected and truncated sample covariance matrix}
\author{Yiming Liu$^1$, Long Yu$^2$, Peng Zhao$^3$ and Wang Zhou$^4$}
\affil{%
$^1$Department of Statistics and Data Science, School of Economics, Jinan University, 601 Huangpu Avenue West, Guangzhou 510632, China; \texttt{liuyiming@jnu.edu.cn}\\
$^2$School of Statistics and Data Science and Institute of Data Science and Statistics, Shanghai University of Finance and Economics, 777 Guoding Road, Shanghai 200433, China; \texttt{yulong@mail.shufe.edu.cn}\\
$^3$School of Mathematics and Statistics, Jiangsu Normal University, 57 Heping Road, Xuzhou 221009, Jiangsu, China; \texttt{zhaop@jsnu.edu.cn}\\
$^4$Department of Statistics and Data Science, National University of Singapore, 6 Science Drive 2, Singapore 117546; \texttt{stazw@nus.edu.sg}}
\date{}

\begin{document}
\begingroup
\linespread{1.15}\selectfont
\maketitle
\endgroup

\phantomsection\label{sec:contents}
	
	\begin{abstract}
		\linespread{1.2}\selectfont
		This paper addresses spike identification in high-dimensional mixture factor models, where the spiked eigenvalues of the covariance matrix may arise from clustered mean vectors and/or latent common factors. The magnitudes of the eigenvalues from these two sources can be comparable, posing a significant challenge to model identification and estimation. We introduce a novel {\it projected and truncated sample covariance matrix} which, with suitable thresholding, consistently recovers the factor loading space regardless of the relative strength of the cluster-driven eigenvalues. Importantly, this consistency holds even when the subspaces induced by the factor structure and the clustered means are partially confounded.	Given this estimated factor space, we propose a projected spectral clustering procedure that removes the factor component and reveals the underlying cluster structure. Furthermore, we develop an iterative refinement algorithm that builds upon these steps to further enhance estimation accuracy. All proposed methods are supported by rigorous theoretical guarantees and are validated through extensive simulations and real data analyses.

	\end{abstract}
	
	\noindent\textbf{Keywords:} clustering methods; factor models; signal identification; spectral analysis; spiked eigenvalues
	

\section{Introduction}\label{sec-intro}


High-dimensional data analysis, where the number of variables $p$ often exceeds the sample size $n$ or both scale significantly, plays a central role in modern statistical learning. Due to the curse of dimensionality, noise amplification, and complex interdependencies among variables, traditional methods often struggle to identify meaningful patterns and may produce unreliable results. A common principle underlying many methods for high-dimensional data is to decompose the observed data into a ``signal'' component that carries structural information and a ``noise'' component that captures random fluctuations. This signal-plus-noise perspective provides a unified framework for understanding how data are generated and forms a foundation for subsequent statistical inference. Specifically, suppose the observed data satisfy
\begin{equation}\label{s_plus_n_model}
	\bfy_i = \bfs_i + \bfeps_i, \quad i=1,\ldots,n,
\end{equation}
where \(\mathbf{s}_i\) represents the signal and \(\boldsymbol{\varepsilon}_i\) is a random noise vector with mean zero. For model \eqref{s_plus_n_model}, from the perspective of random matrix theory, it is well known that, as long as the signal strength is sufficiently large, the spectrum of the sample covariance matrix exhibits several ``spiked'' eigenvalues that are noticeably larger than the rest, while the remaining eigenvalues converge to a bulk spectrum characterized by pure noise (e.g., the Marchenko--Pastur distribution). This phenomenon has been extensively studied; see, e.g., \cite{baiSpectralAnalysisLarge2010, baik2006eigenvalues, benaych2012singular, johnstoneDistributionLargestEigenvalue2001}. The emergence of spiked eigenvalues provides a theoretical basis for identifying signal structure, estimating model parameters, and conducting further statistical inference.

In practice, the signal \(\mathbf{s}_i\) can assume diverse forms. A prevalent specification is the low-rank common factors in factor models, where \(\mathbf{s}_i = \mathbf{B}\mathbf{z}_i\), with \(\mathbf{z}_i\) denoting a low-dimensional random factor vector and \(\mathbf{B}\) representing the corresponding loading matrix. Factor models have emerged as a powerful framework for mitigating the curse of dimensionality and pervasive cross-dependencies, with applications spanning finance, biology, and machine learning; see, e.g., \cite{fama1993common, carvalho2008high, fan2021robust}. Within this literature, principal component analysis (PCA)--based methods serve as the workhorse for estimating the factor loading space and determining the number of factors. See \cite{lam2011estimation, ahn2013eigenvalue, fan2013large, bai2018consistency, cai2020limiting, zhang2025estimating}. On the other hand, modern datasets frequently exhibit heterogeneity, where observations form distinct subgroups that standard factor models---typically assuming a homogeneous population---fail to capture. In such scenarios, one may specify \(\mathbf{s}_i = \boldsymbol{\mu}_{c_i}\), where \(\boldsymbol{\mu}_{c_i} \in \mathbb{R}^p\) denotes the mean vector conditional on the cluster label \(c_i\), yielding a mixture model based on \eqref{s_plus_n_model}. High-dimensional mixture models have also been extensively investigated; see, e.g., \cite{cai2019chime, fan2022asymptotic, han2023eigen, loffler2021optimality}.

Given these two prevalent statistical models within the framework of \eqref{s_plus_n_model}, most existing literature assumes that the signal $\mathbf{s}_i$ arises from a single source---either a factor structure or a mixture structure.
Nevertheless, in practical data analysis, the underlying generative pattern of signals is typically unknown. Restricting the data to follow exclusively either a factor model or a mixture model can lead to severe model misspecification and substantial information loss. Accordingly, we propose the following unified model:
\begin{equation}\label{model setup}
	\mathbf{y}_i = \boldsymbol{\mu}_{c_i} + \mathbf{B}\mathbf{z}_i + \boldsymbol{\varepsilon}_i, \quad i = 1,\ldots, n,
\end{equation}
where $\boldsymbol{\mu}_{c_i} \in \mathbb{R}^p$ denotes the cluster-specific mean vector with label $c_i=1,\ldots,M$, $\mathbf{z}_i$ is a $K$-dimensional random factor vector, $\mathbf{B} \in \mathbb{R}^{p \times K}$ is the factor loading matrix, and $\boldsymbol{\varepsilon}_i$ is a $p$-dimensional noise vector.

\begin{figure}
    \centering
    \includegraphics[width=0.8\linewidth]{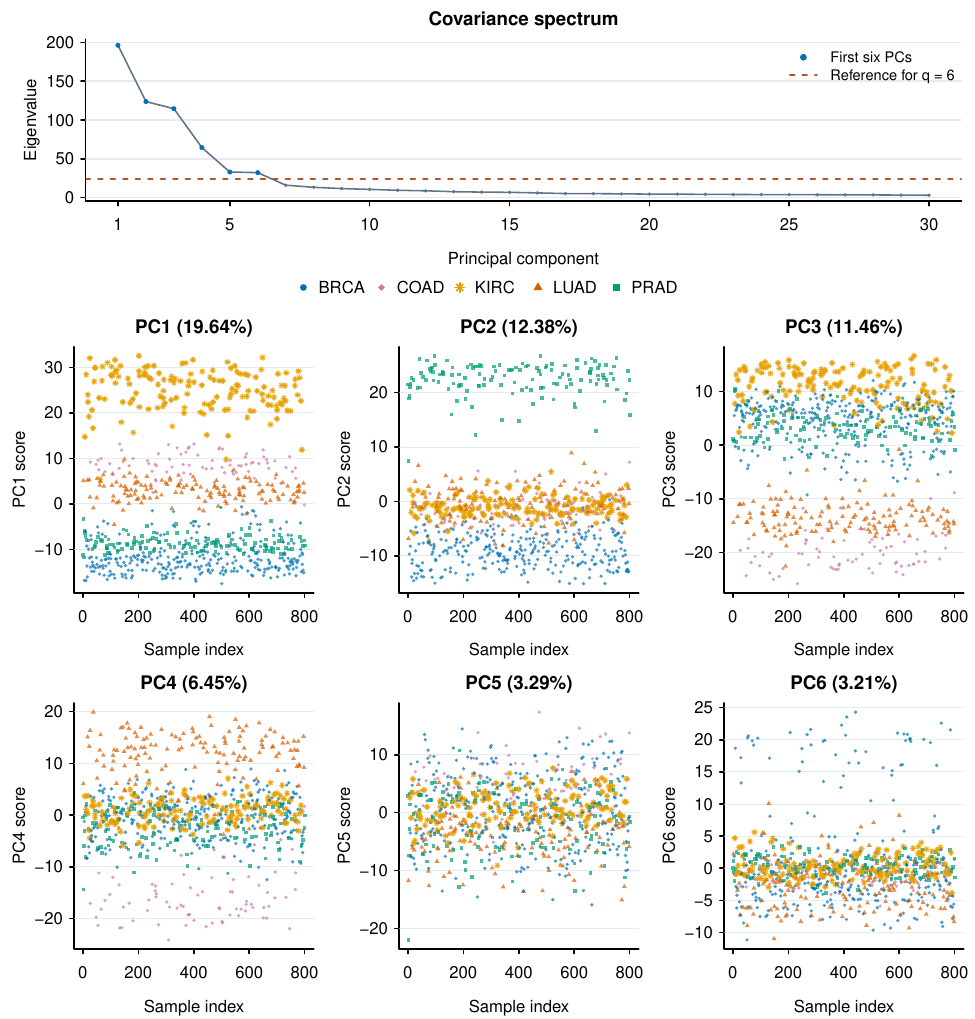}
    \caption{First 30 eigenvalues of the sample covariance matrix and the individual scores of the first six principal components}
    \par\smallskip\noindent{\footnotesize\textit{Alt text:} A scree plot shows a steep drop among the first six eigenvalues. Six score plots show observations by cancer type, with KIRC separated on the first component and PRAD on the second. Later components show more overlap.}
    \label{fig:tcga-intro}
\end{figure}

To illustrate the practical relevance of Model \eqref{model setup}, we consider the TCGA-PANCAN RNA-seq dataset from the UCI Machine Learning Repository \citep{fiorini2016rnaseq},  which contains 20,531 gene expression profiles from 801 samples across five cancer types:  breast invasive carcinoma (BRCA), colon adenocarcinoma (COAD), kidney renal clear cell carcinoma (KIRC), lung adenocarcinoma (LUAD), and prostate adenocarcinoma (PRAD). To reduce dimensionality without using the cancer labels, we exclude genes with zero empirical variance and retain the 1,000 genes with the largest median absolute deviations on the supplied expression scale. 
Figure \ref{fig:tcga-intro} displays the first 30 eigenvalues of the sample covariance matrix and the individual scores of the first six principal components, with observations colored by cancer type. KIRC samples stand apart along the first component, and the second distinguishes many PRAD samples from the other groups. The score plots also reveal substantial variation within cancer types.

The leading components therefore capture both differences between groups and variation within them. Treating a leading component as a common factor and removing it may discard information that distinguishes the groups. Clustering directly on the leading components can also give undue weight to variation shared across groups. This motivates modeling group-specific means and common factors jointly, with the aim of accounting for shared variation while preserving the mean differences that matter for clustering.

To the best of our knowledge, existing research on model \eqref{model setup} remains scarce. \cite{baek2009mixtures} and \cite{murphy2020infinite} have explored analogous frameworks under parametric assumptions, utilizing Expectation-Maximization (EM) algorithms restricted to fixed-dimensional settings without providing any theoretical guarantees. \cite{he2024subgroup} focus on a regression model incorporating subgroup-specific intercepts and latent factors. \cite{zhang2024factor} develop a method for time-series clustering based on factor models with clustered loadings, which is different from model \eqref{model setup} that is based on clustered mean vectors. More closely related to our work, \cite{tang2024factor} address clustering tasks under a similar model, but they assume that factor-driven eigenvalues dominate the covariance spectrum and that the number of factors \(K\) is known a priori. The factor space is then estimated directly via the leading \(K\) principal components. This strategy, however, can fail when the magnitudes of the eigenvalues associated with clustered mean vectors are larger than those attributable to latent factors---such as in the TCGA dataset analyzed earlier. Beyond this difficulty, model \eqref{model setup} presents two additional challenging cases: (i) the signal strengths from the two sources (clustered means and latent factors) are comparable, leading to mixed-order spikes that render their spectral origins indistinguishable;  (ii) the spaces spanned by the mean and loading (column) vectors are non-orthogonal, which complicates the separation of mean-driven and factor-driven components. Moreover, the number of factors \(K\) is typically unknown in practical applications, further exacerbating the difficulty of simultaneous identification of clusters and factors. These intertwined challenges render statistical inference under model \eqref{model setup} highly non-trivial and underscore the necessity of novel methodological and theoretical advancements. In contrast to existing literature, the primary targets of this paper are not only to recover the cluster labels \(\{c_i\}_{i=1}^n\), but also to estimate the underlying factor structure under model \eqref{model setup} in the high-dimensional setting.

To address these targets, we introduce a novel \textit{projected and truncated sample covariance} (see \eqref{eq:projected and truncated sample covariance} below). Unlike conventional estimators, this construction effectively downweights cross-sample distances contaminated by heterogeneous means while preserving the covariance structure induced by common factors. The column space of factor loadings can be consistently estimated via the eigenvectors of this projected and truncated sample covariance. Once the factor loading space is determined, we project the data onto its orthogonal complement, as detailed in \eqref{project yi} below, to eliminate the variability attributed to common factors. We establish the  consistency of vanilla spectral clustering applied to such projected data for cluster label recovery. Finally, we propose an iterative refinement procedure (see Algorithm \ref{Alg: refined}) to further improve the estimation accuracy of both factor loadings and cluster labels.

We summarize the main contributions of this paper as follows:
\begin{enumerate}
	\item We formalize a high-dimensional mixture factor model that simultaneously accommodates latent common factors and group-specific mean shifts. This framework extends classical formulations that rely solely on factor structures or mixture structures, and it is tailored to settings where the two signal sources coexist, exhibit comparable magnitudes, or generate non-orthogonal subspaces.
	
	\item We introduce a projected and truncated sample covariance matrix that selectively attenuates the impact of clustered-mean heterogeneity while preserving the spectral structure induced by latent factors. Under mild regularity conditions, we show that this estimator consistently recovers the factor loading space even when (i) factor-driven and mean-driven eigenvalues are of comparable size, and (ii) the associated signal subspaces are partially confounded. In particular, we do not require the restrictive assumption that factor-driven spikes dominate the spectrum.
	
	\item We develop a projected spectral clustering algorithm under \eqref{model setup} to recover latent cluster labels, and prove the  consistency of the resulting estimators. We further design an iterative scheme that alternates between factor estimation and clustering to refine both components. Through theoretical analysis, numerical simulations, and real data applications, we demonstrate that the proposed procedure achieves favorable practical performance.
\end{enumerate}

The remainder of this paper is structured as follows. Section \ref{sec-method} details the proposed methodology. Theoretical guarantees for the resulting methods are established in Section \ref{sec: theory}. Section \ref{sec: tuning parameters} discusses the selection of tuning parameters. Simulation studies and a real-data analysis are presented in Section \ref{sec:simulation}. Technical proofs and additional simulation results are provided in the Supplementary Material.

\emph{Notation.} Denote $[n]$ the index set $\{1,\ldots,n\}$. $\mathbb{E}(\cdot)$ denotes the expectation, $\mathbb{P}(\cdot)$ denotes the probability, and $\mathbb{I}(\cdot)$ denotes the indicator function. For a  matrix $\bfA$, $\|\bfA\|_{\rm F}$, $\|\bfA\|$, $\|\bfA\|_{\max}$, $\bfA^\top$, and $\text{tr}(\bfA)$ denote its Frobenius norm, spectral norm, largest absolute entry, transpose, and trace, respectively. $\sigma_j(\bfA)$ denotes the $j$-th largest singular value of $\bfA$. $\lambda_j(\bfA)$ and $\lambda_{\min}(\bfA)$ denote the $j$-th largest and minimal eigenvalues of $\bfA$, respectively, if $\bfA$ is a real symmetric matrix.  For two sequences of positive numbers $\{a_n\}_{n\ge 1}$ and $\{b_n\}_{n\ge 1}$, we write $a_n\lesssim b_n$
or $b_n\gtrsim a_n$ if $\limsup_{n\rightarrow\infty}a_n/b_n< \infty$ (or holds with probability tending to one if $\{a_n\}_{n\ge 1}$ and $\{b_n\}_{n\ge 1}$ are random sequences), and write $a_n\asymp b_n$ if and only if $b_n\gtrsim a_n$ and $a_n\gtrsim b_n$
hold simultaneously. We write $a_n\ll b_n$ or $b_n\gg a_n$ if $\limsup_{n\rightarrow\infty}a_n/b_n=0$ (or holds with probability tending to one if $\{a_n\}_{n\ge 1}$ and $\{b_n\}_{n\ge 1}$ are random sequences). $\bfId_n$ and  $\mathbf{1}_n$ are the $n$-dimensional identity matrix and the vector with all the entries being 1, respectively. For an event $\Xi$, $\Xi^c$ denotes its complementary event. $n\vee p$ and $n\wedge p$ stand for $\max\{n,p\}$ and $\min\{n,p\}$, respectively. $|\mathcal{S}|$ denotes the cardinality of the set $\mathcal{S}$.

\section{Methodology}\label{sec-method}
\subsection{Projected and truncated estimation}

 In what follows, we assume that the observed $p\times n$ data matrix $\bfY=(\mathbf{y}_1,\ldots,\mathbf{y}_n)$ follows the mixture factor model \eqref{model setup} with clustered mean vectors. We start with the estimation of the latent factor space.
If the cluster labels $\{c_i\}_{i=1}^n$ were known, one could estimate the factor structure by first demeaning within each cluster and then applying  PCA. In practice, however, these labels are usually unknown. Without cluster-wise centering, the generic PCA will fail to separate the cluster and factor structures. It would not even be possible to understand whether there are any latent clusters for the mean vectors. The reason is that the spiked eigenvalues of the sample covariance matrix may arise from either the latent factors or the differences among cluster means. This point is formalized in Lemma \ref{lem: sample covariance spectral}  in Section \ref{sec: theory}, which shows that the sample covariance matrix typically exhibits more spiked eigenvalues than the true number of factors.
 
To overcome this difficulty, we  develop a new method for estimating the factor loading space under model \eqref{model setup}. We begin with the generic sample covariance matrix of  $\bfY$:
\[
\hat\bfSigma_y=\frac{1}{n-1}\bfY(\bfId_{n}-\frac{1}{n}\mathbf{1}_{n}\mathbf{1}_{n}^\top)\bfY^\top.
\] 
A straightforward expansion shows that $\hat\bfSigma_y$ can be regarded as a  U-statistic, i.e.,
\[
\begin{split}
	&\hat\bfSigma_y=\frac{1}{2n(n-1)}\sum_{1\le i,j\le n}(\bfy_i-\bfy_j)(\bfy_i-\bfy_j)^\top\\
	=&\frac{1}{2n(n-1)}\sum_{\{i,j:c_i =c_j\}}(\bfy_i-\bfy_j)(\bfy_i-\bfy_j)^\top\\
	&\quad{}+\frac{1}{2n(n-1)}\sum_{\{i,j:c_i \ne c_j\}}(\bfy_i-\bfy_j)(\bfy_i-\bfy_j)^\top:=\hat\bfSigma_{y,1}+\hat\bfSigma_{y,2}.
\end{split}
\]
When $c_i=c_j$, it's direct that $(\bfy_i-\bfy_j)$ only depends on the common factors and the noises. As a result, the space spanned by the leading eigenvectors of $\hat\bfSigma_{y,1}$ is supposed to depend mainly on the columns of $\bfB$, but not on the clustered mean vectors. Therefore, our target is to identify $\hat\bfSigma_{y,1}$ from $\hat\bfSigma_y$. When the factors and errors are uncorrelated conditional on the cluster labels $\{c_i\}_{i=1}^n$,
it holds that
\begin{equation}\label{separation expectation}
	\mathbb{E}(\|\bfy_i-\bfy_j\|^2\mid c_i,c_j)=\left\{\begin{aligned}
		&\mathbb{E}(\|\bfB(\bfz_i-\bfz_j)\|^2+\|\bfeps_i-\bfeps_j\|^2), &c_i=c_j,\\
		&\|\bfmu_{c_i}-\bfmu_{c_j}\|^2+\mathbb{E}(\|\bfB(\bfz_i-\bfz_j)\|^2+\|\bfeps_i-\bfeps_j\|^2),&c_i\ne c_j.
	\end{aligned}\right.
\end{equation}
Then, as long as $\min_{k\ne \ell}\|\bfmu_k-\bfmu_\ell\|^2>0$, there is a gap between the two cases in (\ref{separation expectation}). In other words, there exists some threshold $r>0$ such that 
\[
\hat\bfSigma_{y,1}=\frac{1}{2n(n-1)}\sum_{1\le i,j\le n}\mathbb{I}\{\mathbb{E}(\|\bfy_i-\bfy_j\|^2\mid c_i,c_j)\le r\}(\bfy_i-\bfy_j)(\bfy_i-\bfy_j)^\top.
\]
Replacing the expectation $\mathbb{E}(\|\bfy_i-\bfy_j\|^2\mid c_i,c_j)$ with its sample version $\|\bfy_i-\bfy_j\|^2$ leads to a truncated sample covariance matrix.

However, the approximation error of $\|\bfy_i-\bfy_j\|^2$ to its expectation is usually non-negligible, especially in high dimensions. In fact, the high-dimensional random noise $\|\bfeps_i-\bfeps_j\|^2$ usually dominates in (\ref{separation expectation}), obscuring the signal from the mean differences $\|\bfmu_{c_i}-\bfmu_{c_j}\|^2$.  To mitigate this, we propose to first project $\bfy_i$ and $\bfy_j$ to lower-dimensional spaces before calculating the distance. Specifically, given a threshold $r>0$ and a projection direction matrix $\bfP\in\mathbb{R}^{p\times \tilde K}$  for some constant $\tilde K\ll p$, define 
\begin{equation}\label{eq:projected and truncated sample covariance}
    \hat\bfSigma_{y}^{\textup{pt}}(\bfP,r):=\frac{1}{n^2}\sum_{1\le i,j\le n}\mathbb{I}\{\|\bfP^\top(\bfy_i-\bfy_j)\|^2\le r\}(\bfy_i-\bfy_j)(\bfy_i-\bfy_j)^\top
\end{equation}
as the projected and truncated sample covariance matrix (after rescaling). The rationale of projection is straightforward. Note that
\[
\bfP^\top(\bfy_i-\bfy_j)=\bfP^\top(\bfmu_{c_i}-\bfmu_{c_j})+\bfP^\top \bfB(\bfz_i-\bfz_j)+\bfP^\top(\bfeps_i-\bfeps_j).
\] 
Then, as long as $\bfmu_{c_i}-\bfmu_{c_j}$ and $\bfB$ lie in the column space of  $\bfP$, the mean vectors and factors tend to dominate after projection, because  $\mathbb{E}\|\bfP^\top(\bfeps_i-\bfeps_j)\|^2$ is usually upper bounded by $O(\|\bfP\|^2)$ under regular cross-sectional-weak-dependence conditions. Then, we propose to estimate the factor loading space with the top $K$ eigenvectors of $\hat\bfSigma_{y}^{\textup{pt}}(\bfP,r)$. 

To implement the projection, we need to select the projection direction matrix $\bfP$ first. Let $\hat\bfSigma_y=\sum_{i=1}^p\hat\lambda_{y,i}\hat\bfgamma_{y,i}\hat\bfgamma_{y,i}^\top$ be the spectral decomposition of the generic sample covariance matrix, and define  $\hat\bfGamma_{y,\tilde K}=(\hat\bfgamma_{y,1},\ldots,\hat\bfgamma_{y,\tilde K})$, $\hat\bfLambda_{y,\tilde K}=\text{diag}(\hat\lambda_{y,1},\ldots,\hat\lambda_{y,\tilde K})$. Then, we select $\bfP$ as $\hat\bfGamma_{y,\tilde K}\hat\bfLambda_{y,\tilde K}^{-1/2}$ to ensure that $\bfmu_{c_i}-\bfmu_{c_j}$ and $\bfB$ approximately fall in the space spanned by the columns of $\bfP$, and the sizes of $\|\bfP^\top(\bfmu_{c_i}-\bfmu_{c_j})\|$ and $\|\bfP^\top \bfB(\bfz_i-\bfz_j)\|$ are comparable. Moreover, to de-correlate the projection matrix $\bfP$ and the data samples $\bfy_i,\bfy_j$, we further propose a sample-splitting procedure in  the following Algorithm \ref{Alg: loading}, where $\tilde K$, $K$ and the threshold $r$ are taken as tuning parameters to be determined later; see Section \ref{sec: tuning parameters} for details. 

\begin{algorithm}
	\caption{Projected-truncation based factor analysis (PTFA) under sample-splitting}\label{Alg: loading}
    \linespread{1.3}\selectfont
	\begin{algorithmic}
		\REQUIRE Data matrix $\bfY\in\bbr^{p\times n}$,  number of projection directions $\tilde K\ge 1$, threshold $r$, number of factors $K\le \tilde K$.
		
		\ENSURE Estimate of the factor loading space, $\hat \bfB$.

		\STATE  1. Randomly split the data into two almost equally sized halves, indexed by $\mathcal{S}_1$ and $\mathcal{S}_2$, respectively;
        
        \STATE 2. Calculate the generic sample covariance matrix $\hat\bfSigma_{y,\mathcal{S}_1}$ with $\mathcal{S}_1$;
		
		\STATE 3.  Do the eigenvalue decomposition $\hat\bfSigma_{y,\mathcal{S}_1}=\sum_{i=1}^p\hat\lambda_{y,i,\mathcal{S}_1}\hat\bfgamma_{y,i,\mathcal{S}_1}\hat\bfgamma_{y,i,\mathcal{S}_1}^\top$, and let  $\hat\bfGamma_{y,\tilde K,\mathcal{S}_1}=(\hat\bfgamma_{y,1,\mathcal{S}_1},\ldots,\hat\bfgamma_{y,\tilde K,\mathcal{S}_1})$, $\hat\bfLambda_{y,\tilde K,\mathcal{S}_1}=\text{diag}(\hat\lambda_{y,1,\mathcal{S}_1},\ldots,\hat\lambda_{y,\tilde K,\mathcal{S}_1})$;
		
		\STATE 4. Calculate the projected-truncated sample covariance matrix 
        \[
        \hat\bfSigma_{y,\mathcal{S}_2}^{\textup{pt}}(\hat\bfGamma_{y,\tilde K,\mathcal{S}_1}\hat\bfLambda_{y,\tilde K,\mathcal{S}_1}^{-1/2},r)=\frac{1}{|\mathcal{S}_2|^2}\sum_{i,j\in\mathcal{S}_2}\mathbb{I}\{\|\hat\bfLambda_{y,\tilde K,\mathcal{S}_1}^{-1/2}\hat\bfGamma_{y,\tilde K,\mathcal{S}_1}^\top(\bfy_i-\bfy_j)\|^2\le r\}(\bfy_i-\bfy_j)(\bfy_i-\bfy_j)^\top;
        \]

        \STATE 5. Let $\hat\bfB_{\mathcal{S}_2}$ be the matrix composed of the leading $K$ eigenvectors of $\hat\bfSigma_{y,\mathcal{S}_2}^{\textup{pt}}(\hat\bfGamma_{y,\tilde K,\mathcal{S}_1}\hat\bfLambda_{y,\tilde K,\mathcal{S}_1}^{-1/2},r)$.
        
        \STATE 6. Exchange $\mathcal{S}_1$ and $\mathcal{S}_2$ to obtain $\hat\bfSigma_{y,\mathcal{S}_1}^{\textup{pt}}(\hat\bfGamma_{y,\tilde K,\mathcal{S}_2}\hat\bfLambda_{y,\tilde K,\mathcal{S}_2}^{-1/2},r)$ and $\hat\bfB_{\mathcal{S}_1}$;

		  \STATE 7. Let $\hat\bfB$ be the matrix composed of the leading $K$ eigenvectors of $\hat\bfB_{\mathcal{S}_1}\hat\bfB_{\mathcal{S}_1}^\top+\hat\bfB_{\mathcal{S}_2}\hat\bfB_{\mathcal{S}_2}^\top$.
	\end{algorithmic}
\end{algorithm}

Given the estimated factor loading matrix \(\hat{\bfB}\) from Algorithm \ref{Alg: loading}, we proceed to cluster the observations. Standard spectral clustering applied directly to the original data is unsuitable under model \eqref{model setup}, as the principal components derived from \(\hat{\bfSigma}_y\) remain contaminated by the latent factors. To improve accuracy,  we propose a projection-based approach instead.
Specifically, we project each observation into the orthogonal complement of the estimated factor space by defining
\begin{equation}\label{project yi}
    \tilde\bfy_i=\{\bfId-\hat \bfB(\hat \bfB^\top \hat \bfB)^{-1}\hat \bfB^\top\}\bfy_i,
\end{equation}
thereby removing the effect of common factors. Provided the clustered mean vectors \(\{\boldsymbol{\mu}_1,\ldots,\boldsymbol{\mu}_M\}\) are not wholly contained within the column space of \(\hat{\bfB}\), the transformed data \(\{\tilde{\mathbf{y}}_i\}_{i=1}^n\) retain the cluster structure. We then apply spectral clustering to \(\{\tilde{\mathbf{y}}_i\}_{i=1}^n\). This strategy aligns with the factor-adjusted spectral clustering in \cite{tang2024factor}, with the core distinction lying in our method for estimating the factor loading matrix. The complete clustering procedure is outlined in Algorithm \ref{Alg: projected spectral}.

\begin{algorithm}
	\caption{Projected truncation based spectral clustering (PTSC)}\label{Alg: projected spectral}
   \linespread{1.3}\selectfont
	\begin{algorithmic}
		\REQUIRE Data matrix $\bfY\in\bbr^{p\times n}$, estimated factor loading matrix $\hat \bfB$, number of clusters $M>1$, target dimension of  embedding $\tilde M\le M-1$.
		
		\ENSURE Cluster labels $\{\hat c_1,\ldots,\hat c_n\}$.
		
        \STATE  1. Project and demean the data by $\tilde \bfY=\{\bfId-\hat \bfB(\hat \bfB^\top \hat \bfB)^{-1}\hat \bfB^\top\}\bfY(\bfId_n-\frac{1}{n}\mathbf{1}_n\mathbf{1}_n^\top)$;
		
		\STATE 2. Let $\hat \bfU_{\mu}$ be composed of the top $\tilde M$ left singular vectors of $\tilde \bfY$;

		\STATE 3. Perform $k$-means on $\{\hat \bfU_{\mu}^\top \tilde\bfy_i\}_{i=1}^n$, i.e.,
		\[
		(\hat c_1,\ldots,\hat c_n,\hat\bfnu_1,\ldots,\hat\bfnu_M)=\arg\min_{\{c_i\in[M]\}_{i=1}^n, \{\bfnu_m\in\mathbb{R}^{\tilde M}\}_{m=1}^M}\sum_{i=1}^n\|\hat \bfU_{\mu}^\top \tilde\bfy_i-\bfnu_{c_i}\|^2.
		\]
	\end{algorithmic}
\end{algorithm}  
\begin{remark}\label{rmk_on_alg_clustering}
     We conduct the algorithm only when $M>1$ and  $\tilde M\ge 1$. Otherwise, the clustering is not further required, that is, when $\tilde M=0$ or $M=1$, output $\hat c_i=1$ for all $i\in[n]$.  Here the number of clusters $M$, and the target dimension of embedding $\tilde M$ are tuning parameters. 
\end{remark}

\subsection{Refinement: an iterative approach}\label{sec: refine}

Our theoretical results in Section \ref{sec: theory}  establish that Algorithms \ref{Alg: loading} and \ref{Alg: projected spectral} yield consistent estimates for the factor loading space and the cluster labels. A limitation of this approach, however, is that the truncation step in Algorithm \ref{Alg: loading} reduces the effective sample size available for estimation. To further improve the finite-sample performance of the factor modeling and clustering, we propose a refinement to Algorithms \ref{Alg: loading} and \ref{Alg: projected spectral}. As noted in the beginning of Section \ref{sec-method}, if the cluster labels were known, one could estimate the factor loadings by first demeaning the data within each cluster and then applying standard PCA. This motivates us to use the labels estimated from Algorithm \ref{Alg: projected spectral} to demean the data cluster-wisely, and refine the estimated factor loadings with the demeaned data. This refined estimate can, in turn, be used to obtain more accurate cluster labels. We detail this refinement in Algorithm \ref{Alg: refined}.

\begin{algorithm}\label{alg_refine}
	\caption{Refined PTFA and PTSC}\label{Alg: refined}
    \linespread{1.3}\selectfont
	\begin{algorithmic}
		\REQUIRE Data matrix $\bfY\in\bbr^{p\times n}$, initial estimate of the cluster labels $\{\hat c_i\}_{i\in[n]}$, number of factors $K$, target dimension of embedding $\tilde M$, number of clusters $M$.
		
		\ENSURE Refined estimates of the factor loading space and cluster labels.
		
		\STATE  1. Demean the data by letting $\check{\bfy}_i=\bfy_i-\check\bfmu_{\hat c_i}$, where $\check\bfmu_m =\{\sum_{i=1}^n \mathbb{I}(\hat c_i=m)\}^{-1}\sum_{i=1}^n\bfy_i\mathbb{I}(\hat c_i=m)$ for $m\in[M]$;
		
		\STATE 2. Let $\check \bfB$ be the matrix composed of the leading $K$ left singular vectors of $(\check{\bfy}_1,\ldots,\check{\bfy}_n)$;

        \STATE 3. Use $\check \bfB$ instead of $\hat \bfB$ in Algorithm \ref{Alg: projected spectral} to update the cluster labels, denoted by $\{\check c_i\}_{i=1}^n$.
	\end{algorithmic}
\end{algorithm}  

The refined procedure could, in principle, be applied iteratively by restarting with the updated labels \(\{\check c_i\}_{i =1}^n\). However, our numerical studies demonstrate that a single refinement step already yields an estimate of the factor loading space with sufficient accuracy in most cases. Hence, in the current paper we mainly focus on the one-step refinement to balance the computational cost and estimation accuracy.

\section{Theoretical Analysis}\label{sec: theory}
\subsection{Technical assumptions}
Before proceeding, some technical assumptions are required. 

\begin{assumption}\label{asmp: model}(Model Setup) The observations $\{\mathbf{y}_i\}_{i=1}^n$ are  independently and identically (i.i.d.) generated from model \eqref{model setup}. Moreover, there exists a small constant $\tau\in(0,1)$ such that the following conditions hold:
\begin{enumerate}[label=(\roman*)]
    \item The cluster label $c_i$ is independently drawn from the index set $[M]$ according to a probability vector $\bfa:=(\alpha_1,\ldots,\alpha_M)^\top$, where $\alpha_m>\tau$ for all $m\in[M]$ and $\sum_{m=1}^M\alpha_m=1$.
    
    \item The factor vector $\mathbf{z}_i=(z_{i1},\ldots,z_{iK})^\top$ is independent of the cluster label $c_i$, satisfying $\mathbb{E}(\mathbf{z}_i)=\mathbf{0}$, $\mathbb{E}\big(\mathbf{z}_i\mathbf{z}_i^\top\big)=\bfId_K$, and $\mathbb{E}|z_{ij}|^d< \infty$ for any integer $d>0$ and all $j\in[K]$. The matrix
\begin{equation}\label{identification of z}
            \bfSigma_z(x):=\mathbb{E}\bigg[\mathbb{I}\{\|\mathbf{z}_i-\tilde{\mathbf{z}}_i\|^2\le x\}(\mathbf{z}_i-\tilde{\mathbf{z}}_i)(\mathbf{z}_i-\tilde{\mathbf{z}}_i)^\top\bigg],
\end{equation}
is strictly positive definite for any constant $x>0$, where $\tilde{\mathbf{z}}_i$ is an independent copy of $\mathbf{z}_i$.
    
    \item $\bfeps_i=\bfSigma_e^{1/2}\mathbf{e}_i$, where $\bfSigma_e$ is a deterministic $p\times p$ covariance matrix with $\|\bfSigma_e\|\le \tau^{-1}$. The random vector $\mathbf{e}_i=(e_{i1},\ldots,e_{ip})^\top$ has i.i.d. entries, is independent of both $\mathbf{z}_i$ and $c_i$, and satisfies $\mathbb{E}(e_{ij})= 0$, $\mathbb{E}(e_{ij}^2)=1$, and $\mathbb{E}|e_{ij}|^d<\infty$ for any integer $d>0$ and all $j\in[p]$.
\end{enumerate} 
\end{assumption}
\begin{assumption}\label{asmp: size and dimension}
    (Sample size and dimension) The numbers of clusters ($M$) and common factors ($K$) are both fixed integers  as $n\rightarrow \infty$, and there exists a constant integer $\bar d$ such that
    \[
    p\le O(n^{\bar d}),\quad n\le O(p^{\bar d}).
    \]
\end{assumption}

Assumption \ref{asmp: model} imposes a set of regularity conditions on model \eqref{model setup}. The generation mechanism of the cluster label $c_i$ conforms to the standard setting for mixture models, while the conditions imposed on the factors and idiosyncratic noise are mild and consistent with the existing literature on factor models and random matrix theory. Assumption \ref{asmp: size and dimension} imposes conditions on the dimension $p$ and sample size $n$, which allows $p$ to grow polynomially with $n$, and vice versa.

In Assumption \ref{asmp: model}-(ii), the matrix $\bfSigma_z(x)$ defined in \eqref{identification of z} is required to be positive definite for all $x>0$ , which is a key condition for the identifiability of model \eqref{model setup}. In the absence of this condition, the model admits an equivalent reparameterization as
\begin{equation}\label{equivalent form}
     \bfB_{\text{new}}=(\bfmu_1,\ldots,\bfmu_M,\bfB),\quad \mathbf{z}_{i,\text{new}}^\top=(\bfc_i^\top,\mathbf{z}_i^\top),\quad \mathbf{y}_i= \bfB_{\text{new}}\mathbf{z}_{i,\text{new}}+\bfeps_i,
\end{equation}
where $\bfc_i$ is an $M$-dimensional indicator vector with the $c_i$-th entry equal to 1 and all other entries equal to 0. In this case, model \eqref{model setup} reduces to a standard factor model. Although standard PCA can be used to estimate this reduced model, it would be impossible to identify whether there is a clustering structure in the mean vectors, thus leading to more ambiguity in  understanding the data generating process. The reduced model also raises a new challenge for the interpretation of the model, because the number of ``factors'' in \eqref{equivalent form} increases, compared to \eqref{model setup}.

The positive definiteness of $\bfSigma_z(x)$ for all $x>0$ resolves the above identifiability issue between the clustering and factor structures. Specifically, for any independent copy $\tilde{\bfc}_i$ of $\bfc_i$, it holds that $\|\bfc_i-\tilde{\bfc}_i\|\in\{0,\sqrt{2}\}$. Then, for the reparameterized factor vector $\mathbf{z}_{i,\text{new}}$ defined in \eqref{equivalent form}, we  have
\[
(1,0,\ldots,0)\bfSigma_{z_{\text{new}}}(0.5)(1,0,\ldots,0)^\top\le \mathbb{E}\bigg[\mathbb{I}\{\|\bfc_i-\tilde{\bfc}_i\|^2\le 0.5\}\|\bfc_i-\tilde{\bfc}_i\|^2\bigg]=0,
\]
where $\bfSigma_{z_{\text{new}}}(\cdot)$ is defined analogously to \eqref{identification of z} for $\mathbf{z}_{i,\text{new}}$. This implies that $\bfSigma_{z_{\text{new}}}(0.5)$ is not positive definite.  That being said, under Assumption \ref{asmp: model}-(ii), model \eqref{model setup} is not equivalent to the reparameterization in \eqref{equivalent form}. Then, cluster labels will not be misidentified as factors under the positive definiteness condition of $\bfSigma_z(x)$. The requirement that $\bfSigma_z(x)$ is positive definite for all $x>0$ is generally satisfied when $\mathbf{z}_i$ follows a continuous distribution (e.g., the multivariate Gaussian distribution). This condition is then intuitively reasonable: factors with discrete distributions behave identically to clustering indicators and thus should be treated as latent cluster labels rather than genuine factor vectors.

Next, define the non-centralized mean matrix as $\bfmu=(\bfmu_1,\ldots,\bfmu_M)$, and the centralized version as $\tilde\bfmu:=(\bfmu_1,\ldots,\bfmu_M)(\bfId_M-\bfa\mathbf{1}_M^\top)$ with $\bfa$ defined in Assumption \ref{asmp: model}-(i). Let $\tilde\bfmu=\bfU_{\mu} \bfD_{\mu} \bfV_{\mu}^\top$ be the singular value decomposition (SVD) of $\tilde\bfmu$, where $\bfU_{\mu}$ and  $\bfV_{\mu}$ are respectively $p\times M_0$ and $M\times M_0$ matrices with orthogonal columns for some constant $M_0\in[0,M-1]$, and  $\bfD_{\mu}=\text{diag}(\sigma_{\mu,1},\ldots,\sigma_{\mu,M_0})$ with descending order. Note that $\bfmu$ is not required to be full rank and $M_0$ can be equal to 0 (e.g., there is only one cluster). We propose the following assumptions on the mean vectors and the factor loadings, which refer to the signal of clustering and factor analysis, respectively. 

\begin{assumption}\label{asmp: means}
(Signal of clustering) If $M>1$, with the same constant $\tau\in(0,1)$ in Assumption \ref{asmp: model}, it holds as $p\rightarrow \infty$ that
\begin{enumerate}
    \item $\|\bfmu\|_{\max}\le \tau^{-1}$, and  $\sigma_{\mu,M_0}^2\gtrsim (1+p/n)p^\tau$.
    \item Let $\delta=\min_{1\le k\ne \ell\le M}\|\bfmu_k-\bfmu_\ell\|$. We assume that $\delta^2\gtrsim (1+p/n)p^\tau$.
\end{enumerate}
\end{assumption}

\begin{assumption}\label{asmp: factor}
    (Signal of factors)  If $K\ge 1$, with the same constant $\tau\in(0,1)$ in Assumption \ref{asmp: model}, it holds as $p\rightarrow \infty$ that
\[
 \|\bfB\|_{\max}\le \tau^{-1},\quad \bfB^\top \bfB=\bfLambda_B=\text{diag}(\sigma_{B,1}^2,\ldots,\sigma_{B,K}^2),
\]
where the diagonal entries satisfy $ \sigma_{B,1}^2\ge \cdots\ge \sigma_{B,K}^2\gtrsim (1+p/n)p^\tau$.
\end{assumption}

\begin{assumption}\label{asmp: identification}
    (Identification of clusters and factors) If $M_0\ge 1$ or $K\ge 1$, with the same constant $\tau\in(0,1)$ in Assumption \ref{asmp: model}, it holds as $p\rightarrow \infty$ that
    \[
    \sigma_{M_0+K}(\bfU_\mu,\bfB\bfLambda_B^{-1/2})\ge \tau.
    \]
\end{assumption}

    Assumption \ref{asmp: means} requires $\sigma_{\mu,M_0}^2$ and $\delta^2$ to diverge as $n,p\rightarrow\infty$, mainly to ensure that the space spanned by the mean vectors can be consistently estimated, and the difference among clusters is sufficiently strong to be detected. Assumption \ref{asmp: factor} requires $\bfB^\top \bfB$ to be  diagonal  for the identification of the factors and loadings. Specifically, if $\bfB^\top\bfB$ is not diagonal, one can always let $\tilde{\bfB}_{\text{new}}=\bfB\bfU_B$ and $\bfz_{i,\text{new}}=\bfU_B^\top\bfz_i$, where $\bfU_B$ is the eigenvector matrix of $\bfB^\top\bfB$. Then, model \eqref{model setup} can be equivalently written as $\bfy_i=\bfmu_{c_i}+\bfB_{\text{new}}\bfz_{i,\text{new}}+\bfeps_i$, and $\bfB_{\text{new}}$ satisfies Assumption \ref{asmp: factor}. In the literature of factor models, different identification conditions  from Assumption \ref{asmp: factor} have also been studied; see \cite{bai2013principal}. Our method is also applicable under such conditions, while in the current paper we don't pursue this direction.  When $p\asymp n$, the spikes driven by factors are only assumed to grow slowly with the rate $p^\tau$ for some small constant $\tau$. Therefore, Assumption \ref{asmp: factor} allows weak factors in the system.  Since $\sigma_{\mu,M_0}^2$, $\delta^2$, and $\sigma_{B,K}^2$ all grow with the dimension $p$, Assumptions \ref{asmp: means} and \ref{asmp: factor} can also be viewed as additional conditions on the relative sizes of $p$ and $n$.  It is worth mentioning that $\sigma_{B,K}$ is not required to dominate over $\{\sigma_{\mu,1},\ldots,\sigma_{\mu,M_0}\}$, which is a key difference from the assumptions in \cite{tang2024factor}.    Assumption \ref{asmp: identification} requires that $(\bfU_\mu,\bfB\bfLambda_B^{-1/2})$ has full column rank. Then,  the spaces spanned by the mean vectors and factor loadings are not the same, further ensuring the identification.

\subsection{Limiting behavior of the projection matrix.}

Firstly, we investigate the properties of the matrices $\hat\bfGamma_{y,\tilde K,\mathcal{S}_h}$ and $\hat\bfLambda_{y,\tilde K,\mathcal{S}_h}$ for $h=1,2$ used in Algorithm \ref{Alg: loading}, i.e., the eigenvector and diagonal eigenvalue matrices of the sample covariance matrix $\hat\bfSigma_{y,\mathcal{S}_h}$ associated with the leading $\tilde K$ eigenvalues. In fact, since $\mathcal{S}_1$ and $\mathcal{S}_2$ are random subsets of $[n]$, it suffices to directly investigate the large-sample properties of the eigenvalues and eigenvectors of the whole-sample covariance matrix $\hat\bfSigma_y$. To achieve this, we first define its population version and study the associated spectral properties. Following the notation in \eqref{equivalent form}, we define the covariance matrix driven by $\bfc_i$ and $\bfz_i$ as 
\[
\bfSigma_{c,z}:=\frac{1}{n}\sum_{i=1}^n\mathbb{E}\bigg[\big\{\bfmu(\bfc_i-\mathbb{E}\bfc_i)+\bfB\bfz_i\big\}\big\{\bfmu(\bfc_i-\mathbb{E}\bfc_i)+\bfB\bfz_i\big\}^\top\bigg],
\]
with the mean matrix $\bfmu$ defined above Assumption \ref{asmp: means}.
Then, $\mathbb{E}(\hat\bfSigma_y)=\bfSigma_{c,z}+n^{-1}\sum_{i=1}^n\mathbb{E}(\bfeps_i\bfeps_i^\top)$, and $\bfSigma_{c,z}$ dominates under Assumptions \ref{asmp: model}--\ref{asmp: identification}.  By Assumption \ref{asmp: model},
\begin{equation}\label{Sigma_cz}
\begin{split}
    \bfSigma_{c,z}=(\bfmu,\bfB)\left(\begin{matrix}
        &\text{diag}(\bfa)-\bfa\bfa^\top&\mathbf{0}\\
        &\mathbf{0}&\bfId_K
    \end{matrix}\right)(\bfmu,\bfB)^\top=(\tilde\bfmu,\bfB)\left(\begin{matrix}
        &\text{diag}(\bfa)&\mathbf{0}\\
        &\mathbf{0}&\bfId_K
    \end{matrix}\right)(\tilde\bfmu,\bfB)^\top.
\end{split}
\end{equation}
Under Assumptions \ref{asmp: means}, \ref{asmp: factor}, and \ref{asmp: identification}, it's direct that the rank of $\bfSigma_{c,z}$ is $(M_0+K)$. Define the spectral decomposition of $\bfSigma_{c,z}$ as 
\[
\bfSigma_{c,z}=\bfGamma_0\bfLambda_0\bfGamma_0^\top,
\]
where $\bfGamma_0=(\bfgamma_{0,1},\ldots,\bfgamma_{0,M_0+K})$, and $\bfLambda_0=\text{diag}(\lambda_{0,1},\ldots,\lambda_{0,M_0+K})$. Then, if $M_0+K\ge 1$, by Weyl's theorem,
\begin{equation}\label{population lambda}
    \min\{\sigma_{\mu,M_0}^2,\sigma_{B,K}^2\}\lesssim \lambda_{0,M_0+K}\le \lambda_{0,1}\asymp \max\{\sigma_{\mu,1}^2,\sigma_{B,1}^2\}.
\end{equation}
In fact, $\{\lambda_{0,j}\}_{j=1}^{M_0+K}$ and $\{\bfgamma_{0,j}\}_{j=1}^{M_0+K}$ serve as the asymptotic limits for the leading eigenvalues and eigenvectors of $\hat\bfSigma_y$, respectively, shown in the next lemma.

\begin{lemma}\label{lem: sample covariance spectral}
Let $\hat\lambda_{y,j}$ be the $j$-th largest eigenvalue of $\hat\bfSigma_y$, and $\hat\bfgamma_{y,j}$ be the associated eigenvector. Then, under Assumptions \ref{asmp: model} to \ref{asmp: identification}, as $n\rightarrow\infty$, it holds that
\[
\begin{split}
    &\big|\frac{\hat\lambda_{y,j}}{\lambda_{0,j}}-1\big|\le O_{\rm p}\bigg(\frac{1}{\sqrt{n}}+\sqrt{\frac{n\vee p}{n\lambda_{0,j}}}\bigg),\quad \forall j=1,\ldots,M_0+K,\\
&\big|\hat\lambda_{y,j}\big|\le O_{\rm p}\bigg(\frac{n\vee p}{n}\bigg),\quad \forall j> M_0+K.
\end{split}
\]
Further for the eigenvectors, if $M_0+K\ge 1$, we have
\[
\mathbb{P}\bigg(\|\hat\bfGamma_y\hat\bfGamma_y^\top-\bfGamma_0\bfGamma_0^\top\|_{\rm F}^2\ge x\bigg)\le O(n^{-d}),
\]
for any constant $x>0$ and integer $d>0$, where $\hat\bfGamma_y=(\hat\bfgamma_{y,1},\ldots,\hat\bfgamma_{y,M_0+K})$.
\end{lemma}

\subsection{Consistency of the initial estimation of the factor loading space}
    Now, we justify the effect of the projection and truncation steps, by showing that $\hat \bfB$ from Algorithm \ref{Alg: loading} asymptotically lies in the space spanned by the columns of $\bfB$. To proceed, we first provide a suitable choice for the threshold $r$ in Algorithm \ref{Alg: loading}. Recall that $\bfV_\mu^\top$ is the $M_0\times M$ right singular vector matrix of $\tilde\bfmu$. Let $\bfv_{\mu,m}$ be the $m$-th column of $\bfV_\mu^\top$. Then, the next proposition provides a rough lower bound for the distance between any two projected observations.

    \begin{proposition}\label{prop projection}
Under Assumptions \ref{asmp: model} to \ref{asmp: identification}, it holds that
\begin{equation}\label{projection population}
    \left\|\bfLambda_0^{-1/2}\bfGamma_0^\top\left\{(\bfmu_{c_i}-\bfmu_{c_j})+\bfB(\bfz_i-\bfz_j)\right\}\right\|^2=\left\|\{\bfV_\mu^\top\text{diag}(\bfa)\bfV_\mu\}^{-1/2}(\bfv_{\mu,c_i}-\bfv_{\mu,c_j})\right\|^2+\|\bfz_i-\bfz_j\|^2
\end{equation}
for any $i,j\in[n]$. Moreover,  if $M_0=M-1$, we always have $\|\{\bfV_\mu^\top\text{diag}(\bfa)\bfV_\mu\}^{-1/2}(\bfv_{\mu,c_i}-\bfv_{\mu,c_j})\|^2\ge 4$ for any $c_i\ne c_j$.
\end{proposition}

    By Lemma \ref{lem: sample covariance spectral} and Proposition \ref{prop projection},  the projected distance $\|\hat\bfLambda_{y,\tilde K}^{-1/2}\hat\bfGamma_{y,\tilde K}^\top(\bfy_i-\bfy_j)\|^2$ should asymptotically exceed $\|\{\bfV_\mu^\top\text{diag}(\bfa)\bfV_\mu\}^{-1/2}(\bfv_{\mu,c_i}-\bfv_{\mu,c_j})\|^2$ when the two observations are from different clusters. That being said, to asymptotically remove all the cross-cluster pairs in \eqref{eq:projected and truncated sample covariance}, it suffices to set the threshold $r$ smaller than $\min_{m\ne \ell}\|\{\bfV_\mu^\top\text{diag}(\bfa)\bfV_\mu\}^{-1/2}(\bfv_{\mu,m}-\bfv_{\mu,\ell})\|^2$. In particular, if the mean vectors $\{\bfmu_1,\ldots,\bfmu_M\}$ are not linearly dependent (thus $M_0=M-1$), we can set $r$ as any constant smaller than $4$.  The next theorem justifies the consistency of the estimated loading space $\hat\bfB$ with such $r$.

\begin{theorem}\label{thm: truncated spectral}
Under Assumptions \ref{asmp: model} to \ref{asmp: identification}, if $\tilde K=M_0+K$ in Algorithm \ref{Alg: loading} and there exists some constant $\tau_0>0$ such that $\min_{m\ne \ell}\|\{\bfV_\mu^\top\text{diag}(\bfa)\bfV_\mu\}^{-1/2}(\bfv_{\mu,m}-\bfv_{\mu,\ell})\|^2\ge \tau_0$, then for any  constants $r\in(0,\tau_0)$ and $\zeta\in(0,r)$, we have
\[
\begin{split}
    &\lambda_j \left(\hat\bfSigma_{y,\mathcal{S}_1}^{\textup{pt}}(\hat\bfGamma_{y,\tilde K,\mathcal{S}_2}\hat\bfLambda_{y,\tilde K,\mathcal{S}_2}^{-1/2},r)\right )\ge \sigma_{B,K}^2\lambda_{\min}\big(\bfSigma_z(r-\zeta)\big) \{\sum_{m=1}^M\alpha_m^2+o_{\rm p}(1)\}+O_{\rm p}\Big(\frac{n\vee p}{n}\Big),\quad j\in[K],\\
    &\lambda_{K+1}\left(\hat\bfSigma_{y,\mathcal{S}_1}^{\textup{pt}}(\hat\bfGamma_{y,\tilde K,\mathcal{S}_2}\hat\bfLambda_{y,\tilde K,\mathcal{S}_2}^{-1/2},r)\right )\le O_{\rm p}\big(\frac{n\vee p}{n}\big).
 \end{split}
\]
The same bounds hold if exchanging $\mathcal{S}_1$ and $\mathcal{S}_2$. Further, for the estimated loading matrix $\hat \bfB$, if  $K\ge 1$, it holds that
\begin{equation}\label{convergence rate of hat B}
\begin{split}
        \|\hat \bfB\hat \bfB^\top-\bfB\bfLambda_B^{-1}\bfB^\top\|_{\rm F}=&O_{\rm p}\bigg(\sqrt{\frac{n\vee p}{n\sigma_{B,K}^2}}\bigg).
\end{split}
\end{equation}

\end{theorem}

In Theorem \ref{thm: truncated spectral}, the condition $\min_{m\ne \ell}\|\{\bfV_\mu^\top\text{diag}(\bfa)\bfV_\mu\}^{-1/2}(\bfv_{\mu,m}-\bfv_{\mu,\ell})\|^2\ge \tau_0$ is to ensure the identification of different clusters, and can easily hold even if the centered mean matrix $\tilde\bfmu$ is rank deficient. For illustration, consider a toy example where $M=3$, $\bfmu_2=0.5\bfmu_1$, $\bfmu_3=-0.5\bfmu_1$, and $\alpha_1=\alpha_2=\alpha_3=1/3$. Then, $M_0=\text{rank}(\tilde\bfmu)=1<M-1$, but the condition holds because $\min_{m\ne \ell}\|\bfv_{\mu,m}-\bfv_{\mu,\ell}\|^2\ge 1/6$ and $\lambda_{\min}(\{\bfV_\mu^\top\text{diag}(\bfa)\bfV_\mu\}^{-1/2})\ge 1$. More importantly, because $\sigma_{B,K}^2\gg n^{-1}(n\vee p)$ by Assumption \ref{asmp: factor} and $\lambda_{\min}\big(\bfSigma_z(r-\zeta)\big)$ is strictly positive by Assumption \ref{asmp: model}-(ii), Theorem \ref{thm: truncated spectral} indicates that there is a gap for the $K$-th and $(K+1)$-th eigenvalues of the projected and truncated sample covariance matrices. This motivates an information criterion for the determination of the number of factors, $K$; see the detailed procedure in Section \ref{sec: tuning parameters}. Further, \eqref{convergence rate of hat B} justifies the consistency of the proposed estimator for the factor loading space. The convergence rate in \eqref{convergence rate of hat B} matches with that of the PCA estimator under standard factor models without mixture structure.

\subsection{Consistency of the clustering}

    Next, we establish large-sample properties for the projected spectral clustering procedure in Algorithm \ref{Alg: projected spectral}. We only consider the non-trivial case where $M>1$ and $K\ge 1$. Otherwise, if $M=1$, there is no need to apply the clustering procedure; if $K=0$, Algorithm \ref{Alg: projected spectral} reduces to standard spectral clustering.

\begin{theorem}\label{thm: clustering consistency}
    Under the Assumptions of Theorem \ref{thm: truncated spectral}, if $M>1$, $K\ge 1$, and the target dimension of embedding in Algorithm \ref{Alg: projected spectral} satisfies  $ \tilde M\in[M_0, M-1]$,  then there exists a bijection $\phi$ from $[M]$ to $[M]$ such that:
\begin{equation}\label{weak consistency}
        \frac{1}{n}|\{i\in[n]: \hat c_i\ne \phi(c_i)\}|\le O_{\rm p}\bigg(\frac{n\vee p}{n\delta^2}\bigg).
\end{equation} 
\end{theorem}

By Theorem \ref{thm: clustering consistency}, the misclustering rate  of the initial estimators $\{\hat c_i\}_{i=1}^n$ (after permutation) converges polynomially with the signal strength $\delta$. Then, under Assumption \ref{asmp: means}, the misclustering rate converges to zero in probability, matching with the results in the literature under generic clustering structure without factors; see Proposition 3.1 in \cite{zhang2024leave} for example.  If the errors $\bfeps_i$ are Sub-Gaussian random vectors, the convergence rate in \eqref{weak consistency} can be further improved to decaying exponentially with $\delta$, by adopting a sample-splitting strategy in Algorithm \ref{Alg: projected spectral} similarly to that used in Algorithm 2 in \cite{tang2024factor}.

\subsection{Consistency of the refined estimators}

The following theorem establishes the consistency of the refined factor loadings and cluster labels from Algorithm \ref{Alg: refined}.

\begin{theorem}\label{thm: refined}
    Under the same assumptions in Theorem \ref{thm: clustering consistency}, if the initial cluster labels $\{\hat c_i\}_{i\in[n]}$ in Algorithm \ref{Alg: refined} are estimated from Algorithm \ref{Alg: projected spectral}, then 
\begin{equation}\label{refined loading consistency}
    \|\check \bfB\check \bfB^\top-\bfB\bfLambda_B^{-1}\bfB^\top\|_{\rm F}=O_{\rm p}\bigg(\sqrt{\frac{n\vee p}{n\sigma_{B,K}^2}}\bigg).
\end{equation}
 Moreover, there also exists a bijection $\check\phi$ from $[M]$ to $[M]$ such that
    \[
        \frac{1}{n}|\{i\in[n]: \check c_i\ne \check\phi(c_i)\}|\le O_{\rm p}\bigg(\frac{n\vee p}{n\delta^2}\bigg).
    \]
\end{theorem}

We note that even  after truncation, the effective sample size in Algorithm \ref{thm: truncated spectral} is still proportional to $n$, which is of the same order as that in Algorithm \ref{Alg: refined}. This is the reason why 
the convergence rates of the refined estimators in Theorem \ref{thm: refined} are the same as those in Theorem \ref{thm: truncated spectral} and \ref{thm: clustering consistency}. However, in finite samples,  a one-step refinement always tends to improve estimation accuracy, especially for the recovery of the factor loading space; see the  evidence detailed in our simulation studies in Section \ref{sec:simulation}.

\section{Selection of tuning parameters}\label{sec: tuning parameters}

There are several tuning parameters in Algorithms \ref{Alg: loading}, \ref{Alg: projected spectral}, and \ref{Alg: refined}, which need to be selected preliminarily. Specifically, the tuning parameters are: the rank of projection matrix $\tilde K$, the threshold $r$, the number of factors $K$, the number of clusters $M$, and the target dimension of embedding $\tilde M$.

The number of clusters $M$ is a standard parameter in clustering problems, which is usually determined by the user in advance based on external information. Hence, in this paper, we follow the standards of the literature and treat $M$ as a given constant; see \cite{tang2024factor} for example. Otherwise, one may follow standard cross-validation procedures such as in \cite{Tarekegn2020CV} to select $M$.

For $\tilde K$, Theorem \ref{thm: truncated spectral} indicates that a suitable choice is $\tilde K=M_0+K$, which is the total number of spikes in the population covariance matrix. There are extensive studies on the selection of $\tilde K$ in the literature of spiked covariance models; see \cite{cai2020limiting} and the references therein for example. 

Next, for the target dimension of embedding $\tilde M$ in  Algorithm \ref{Alg: projected spectral}, Theorem \ref{thm: clustering consistency} indicates that a natural choice is $\tilde M=M_0$. Since $\tilde K=M_0+K$ is selected first, it suffices to further select $K$  and let $\tilde M=\tilde K-K$. Therefore, we mainly focus on the selection of $r$ and $K$.

By Theorem \ref{thm: truncated spectral}, given a suitable constant $r\in(0,\tau_0)$, there is also a significant gap between the $K$-th and $(K+1)$-th eigenvalues of  $\hat\bfSigma_{y,\mathcal{S}_1}^{\textup{pt}}(\hat\bfGamma_{y,\tilde K,\mathcal{S}_2}\hat\bfLambda_{y,\tilde K,\mathcal{S}_2}^{-1/2},r)$ (or $\hat\bfSigma_{y,\mathcal{S}_2}^{\textup{pt}}(\hat\bfGamma_{y,\tilde K,\mathcal{S}_1}\hat\bfLambda_{y,\tilde K,\mathcal{S}_1}^{-1/2},r)$). Therefore, standard information criterion or  eigenvalue ratio  approaches  \citep{ahn2013eigenvalue} are sufficient to  select $K$. However, as stated in Section \ref{sec: refine}, the truncation step may reduce the effective sample size and lead to unsatisfactory performance in finite samples. A more accurate approach is to select $K$ with the refined and demeaned samples $(\check\bfy_1,\ldots,\check\bfy_n)$ present in Algorithm \ref{Alg: refined}. To be concrete, given $r$, let $\hat c_i(r,k)$ be the estimated label for $\bfy_i$ from Algorithm \ref{Alg: projected spectral} by setting $K=k$ and $\tilde M=\tilde K-k$. Then, demean the samples cluster-wisely based on $\{\hat c_i(r,k)\}_{i=1}^n$ to obtain $\{\check\bfy_i(r,k)\}_{i=1}^n$, and calculate the eigenvalues of $n^{-1}\sum_{i=1}^n\check\bfy_i(r,k)\check\bfy_i(r,k)^\top$, denoted by $\{\check\lambda_{y,1}(r,k),\ldots,\check\lambda_{y,p}(r,k)\}$. We use the following information criterion to select $K$: 
\begin{equation}\label{hat K estimate}
    \hat K(r)=\arg\min_{k\le \bar k_0} IC(r,k),\quad \text{with}\quad IC(r,k):=\check\lambda_{y,k+1}(r,k)+kP_n,
\end{equation}
where $\bar k_0$ is a preliminary upper bound for $K$ and $P_n=C\max\{1,p/n\}\log(n\vee p)$ is a penalty. In our simulation and real data analysis, we set $C=0.25$. The next theorem justifies the consistency of $\hat K(r)$.

\begin{theorem}\label{thm: select K}
    Under the same  Assumptions in Theorem \ref{thm: clustering consistency}, if in \eqref{hat K estimate} $\bar k_0\ge K$ is a constant and 
    \[
    \frac{n\vee p}{n}\ll P_n\ll \sigma^2_{B,K},
    \]
    we have $\mathbb{P}(\hat K(r)=K)\rightarrow 1$ for any constant $r\in(0,\tau_0)$ with $\tau_0$ specified in  Theorem \ref{thm: truncated spectral}.
\end{theorem}

To further determine $r$, empirically we suggest to set $\tau_0=4$ (associated with the case $M_0=M-1$), and simultaneously select $r$ and $K$ by 
\begin{equation}\label{rk_chosen}
    (\hat r,\hat K)=\arg\min_{0<r<4,k\le \bar k_0}\check\lambda_{y,k+1}(r,k)+kP_n.
\end{equation}
Our numerical studies in Section \ref{sec:simulation} justify the effectiveness of the above selection criteria.

\section{Simulation}\label{sec:simulation}


We examine the finite-sample performance of the proposed procedures for factor-space estimation and clustering under model~\eqref{model setup}. We first consider mixed mean and factor signals under two configurations of the cluster means. We then vary the strengths of the mean and factor signals one at a time to assess how each affects factor-space recovery and clustering. This section presents the results for Gaussian idiosyncratic errors. The Supplementary Material reports the results for non-Gaussian errors, the factor-rank selection rates by setting, and additional experiments with AR(1) factor scores under two orientations of the mean and factor spaces. In Section~\ref{sec:tcga}, we apply the proposed procedures to the TCGA dataset introduced in Section~\ref{sec-intro}.

\subsection{Factor and cluster analysis under mixed cases}\label{sec_data generating}

We generate observations from model \eqref{model setup},
\[
\mathbf{y}_i=c\boldsymbol{\mu}_{c_i}+\bfB\mathbf{z}_i+\boldsymbol{\varepsilon}_i,
\qquad i=1,\ldots,n,
\]
where $c\in\{0.3,0.5,0.7\}$ as a common scale for the mean and factor signals, the labels $c_i$ are assigned deterministically and evenly across clusters. 
 Recalling $\bfmu=(\bfmu_1,\ldots,\bfmu_M)$ and $\tilde\bfmu:=(\bfmu_1,\ldots,\bfmu_M)(\bfId_M-\bfa\mathbf{1}_M^\top)$, we assume that $\bfmu_k$'s are independent standard Gaussian vectors.
The centered mean matrix $\tilde\bfmu$ then has rank $M_0=M-1$ almost surely, which is referred to the case of {\it Maximal mean rank}.
We also consider a square configuration in which four distinct cluster means span a two-dimensional space. For $M=4$, let $\mathbf u_1$ and $\mathbf u_2$ be the first two left singular vectors of their centered mean matrix $\tilde\bfmu$. We replace the reference means $\bfmu$ by the columns of
\begin{equation}\label{eq:simulation-square}
\frac{\|\tilde\bfmu\|_{\mathrm F}}{\sqrt{8}}
\bigl(-\mathbf u_1-\mathbf u_2,,
-\mathbf u_1+\mathbf u_2,,
\mathbf u_1-\mathbf u_2,,
\mathbf u_1+\mathbf u_2\bigr),
\end{equation}
which is centered, has rank two, and has the same Frobenius norm as the centered reference matrix,  denoted by the case of {\it Reduced mean rank}.

The factor scores are generated independently as $\mathbf{z}_i\sim N(\mathbf{0},I_K)$. To examine the effect of serial dependence, we also consider a stationary AR(1) design in the Supplementary Material. We set
\[
\bfB=\bfU_B\bfLambda_B^{1/2},
\qquad
\bfLambda_B=\operatorname{diag}(\sigma_{B,1}^2,\ldots,\sigma_{B,K}^2),
\]
where $\bfU_B$ is obtained by orthonormalizing a Gaussian matrix drawn independently of the means. Let $s_\mu$ be the largest singular value of the reference matrix $\tilde\bfmu$. In both mean configurations, we draw the loading strengths according to
\[
\frac{\sigma_{B,1}}{cs_\mu}\sim\operatorname{Unif}\!\left(\frac54,\frac32\right),
\qquad
\frac{\sigma_{B,j}}{cs_\mu}\stackrel{\mathrm{i.i.d.}}{\sim}
\operatorname{Unif}\!\left(\frac13,\frac23\right),
\qquad j=2,\ldots,K.
\]
Thus, one loading singular value exceeds the reference mean singular value, while the others are smaller. 
We generate the idiosyncratic errors as $\boldsymbol{\varepsilon}_i=\bfSigma_e^{1/2}\mathbf{e}_i$, where
\[
\bfSigma_e=\bfU_e\operatorname{diag}(d_1,\ldots,d_p)\bfU_e^\top,
\qquad
d_j\stackrel{\mathrm{i.i.d.}}{\sim}\operatorname{Unif}(1/2,1),
\] $\bfU_e$ is an independent random orthogonal matrix, and the coordinates of $\mathbf e_i$ are independently drawn from the standard Gaussian distribution. 

In what follows, we take $M,K\in\{2,4\}$ and $n,p\in\{200,400\}$ under the {\it Maximal mean rank} case. In particular, when $M=4$, we also include the {\it Reduced mean rank} case. We use 500 replications for each setting.
For the proposed procedures, we supply the joint projection dimension $\tilde K=M_0+K$ and select the factor rank $K$ and truncation threshold $r$ jointly by \eqref{rk_chosen}.

We first assess how accurately the procedure selects the factor rank, since the selected rank determines the dimension of the loading space removed before clustering. We consider candidate ranks $k=0,\ldots,\tilde K$ and thresholds in the grid
\[
\mathcal R=\{0.10,0.25,0.50,\ldots,3.75,3.95\}.
\]
For each pair $(k,r)$, we estimate the loading space using Algorithm~\ref{Alg: loading} and cluster the factor-adjusted observations using an embedding of dimension $\tilde K-k$. We select $(\widehat K,\widehat r)$ by minimizing the criterion in \eqref{rk_chosen} over these pairs. If several pairs attain the minimum, we choose the smallest rank and then the largest threshold at that rank. We then apply one step of Algorithm~\ref{Alg: refined}, holding $\widehat K$ fixed. Table~\ref{tab:sim-ranks} summarizes rank selection in the Gaussian
mixed-case study. Correct selection improves sharply as $c$ (signal scale) increases. 

\begin{table}[htbp]
\centering
\caption{Factor-rank selection under Gaussian innovations in the mixed-case study. Entries are percentages pooled over all settings at each scale.}
\label{tab:sim-ranks}
\small
\begin{tabular}{@{}lrrr@{}}
\toprule
Setting & Correct & Under & Over \\
\midrule
\multicolumn{4}{@{}l}{\textit{Mixed mean and factor signals}} \\
$c=0.3$ & 63.90 & 35.23 & 0.87 \\
$c=0.5$ & 99.93 & 0.00 & 0.07 \\
$c=0.7$ & 100.00 & 0.00 & 0.00 \\
\bottomrule
\end{tabular}
\end{table}

For factor analysis, let $P_B=\bfU_B\bfU_B^\top=\bfB\bfLambda_B^{-1}\bfB^\top$ denote the true loading-space projector. We measure the initial and refined estimation errors by
\[
\bigl\|\hat{\bfB}\hat{\bfB}^{\top}-P_B\bigr\|_{\mathrm F}
\qquad\text{and}\qquad
\bigl\|\check{\bfB}\check{\bfB}^{\top}-P_B\bigr\|_{\mathrm F},
\]
where $\hat{\bfB}$ and $\check{\bfB}$ are the orthonormal loading bases from Algorithms~\ref{Alg: loading} and~\ref{Alg: refined}, respectively. This loss reflects errors in both the dimension and orientation of the estimated space. We take conventional factor analysis (FA) as a benchmark with given factor numbers.
For clustering, we report the proportion of misclassified observations after the best permutation of the estimated labels. We compare PTSC and r-PTSC with factor-adjusted spectral clustering (FASC) \citep{tang2024factor}, K-means on the centered observations, and Spectral clustering (PCA-KM). 
Here FA and FASC use the true factor rank, while PTFA uses the estimated one. 

Tables~\ref{tab:factor-mixed-normal-c050} and~\ref{tab:cluster-mixed-normal-c050} report the factor-space estimation and clustering results, respectively, for the signal scale $c=0.5$. For factor analysis, r-PTFA has smaller errors than FA across the settings shown. For clustering, both PTSC and r-PTSC achieve low misclustering rates under the maximal and reduced mean-rank designs. The results for $c=0.3$ and $c=0.7$ are given in the Supplementary Material, which demonstrate a similar pattern as the cases of $c=0.5$. In general, the proposed procedures improve factor-space estimation while preserving the mean differences needed for clustering. 

\begin{table}[htbp]
\centering
\caption{Factor-space estimation with Gaussian innovations at $c=0.5$.
Entries give mean Frobenius errors for the loading-space projectors with
standard deviations in parentheses. Boldface indicates the lowest mean
error for each setting.}
\label{tab:factor-mixed-normal-c050}
\footnotesize
\linespread{1.05}\selectfont
\setlength{\tabcolsep}{2.5pt}
\renewcommand{\arraystretch}{1.04}
\begin{tabular}{@{}cc*{6}{c}@{}}
\toprule
 & & \multicolumn{3}{c}{$p=200$} & \multicolumn{3}{c}{$p=400$} \\
\cmidrule(lr){3-5}\cmidrule(lr){6-8}
$(M,K)$ & $n$ & PTFA & r-PTFA & FA & PTFA & r-PTFA & FA \\
\midrule
\multicolumn{8}{@{}l}{\textit{Maximal mean rank ($M_0=M-1$)}} \\
\multirow{2}{*}{$(2,2)$} & 200 & 0.775\,(0.305) & \textbf{0.392}\,(0.089) & 1.387\,(0.064) & 0.613\,(0.184) & \textbf{0.380}\,(0.071) & 1.386\,(0.074) \\
 & 400 & 0.534\,(0.249) & \textbf{0.274}\,(0.055) & 1.387\,(0.058) & 0.441\,(0.174) & \textbf{0.273}\,(0.051) & 1.398\,(0.039) \\
\addlinespace[2pt]
\multirow{2}{*}{$(2,4)$} & 200 & 1.714\,(0.376) & \textbf{0.661}\,(0.116) & 1.484\,(0.034) & 1.373\,(0.362) & \textbf{0.638}\,(0.079) & 1.483\,(0.027) \\
 & 400 & 1.325\,(0.542) & \textbf{0.468}\,(0.065) & 1.444\,(0.028) & 0.876\,(0.389) & \textbf{0.457}\,(0.054) & 1.448\,(0.016) \\
\addlinespace[2pt]
\multirow{2}{*}{$(4,2)$} & 200 & 0.575\,(0.253) & \textbf{0.363}\,(0.071) & 0.924\,(0.412) & 0.493\,(0.196) & \textbf{0.355}\,(0.066) & 0.878\,(0.421) \\
 & 400 & 0.391\,(0.248) & \textbf{0.255}\,(0.051) & 0.856\,(0.453) & 0.327\,(0.121) & \textbf{0.257}\,(0.049) & 0.858\,(0.464) \\
\addlinespace[2pt]
\multirow{2}{*}{$(4,4)$} & 200 & 1.633\,(0.312) & \textbf{0.620}\,(0.106) & 1.581\,(0.362) & 1.407\,(0.296) & \textbf{0.616}\,(0.073) & 1.637\,(0.366) \\
 & 400 & 1.186\,(0.439) & \textbf{0.435}\,(0.054) & 1.526\,(0.376) & 0.875\,(0.330) & \textbf{0.439}\,(0.054) & 1.599\,(0.415) \\
\midrule
\multicolumn{8}{@{}l}{\textit{Reduced mean rank ($M=4$, $M_0=2$)}} \\
\multirow{2}{*}{$(4,2)$} & 200 & 0.838\,(0.343) & \textbf{0.363}\,(0.071) & 1.158\,(0.322) & 0.680\,(0.254) & \textbf{0.355}\,(0.066) & 1.145\,(0.336) \\
 & 400 & 0.527\,(0.260) & \textbf{0.256}\,(0.051) & 1.102\,(0.369) & 0.429\,(0.151) & \textbf{0.257}\,(0.049) & 1.163\,(0.345) \\
\addlinespace[2pt]
\multirow{2}{*}{$(4,4)$} & 200 & 1.793\,(0.360) & \textbf{0.609}\,(0.081) & 1.820\,(0.221) & 1.574\,(0.355) & \textbf{0.616}\,(0.073) & 1.883\,(0.168) \\
 & 400 & 1.406\,(0.581) & \textbf{0.434}\,(0.054) & 1.825\,(0.207) & 0.971\,(0.456) & \textbf{0.439}\,(0.054) & 1.864\,(0.202) \\
\bottomrule
\end{tabular}
\end{table}

\begin{table}[htbp]
\centering
\caption{Clustering with Gaussian innovations at $c=0.5$. Each cell gives the mean misclustering proportion with its standard deviation in parentheses below. Boldface indicates the lowest mean at the displayed precision for each setting.}
\label{tab:cluster-mixed-normal-c050}
\footnotesize
\linespread{1.05}\selectfont
\setlength{\tabcolsep}{2.5pt}
\renewcommand{\arraystretch}{1.04}
\begin{tabular}{@{}cc*{5}{c}@{\hspace{7pt}}*{5}{c}@{}}
\toprule
 & & \multicolumn{5}{c}{$p=200$} & \multicolumn{5}{c}{$p=400$} \\
\cmidrule(lr){3-7}\cmidrule(lr){8-12}
$(M,K)$ & $n$ & PTSC & r-PTSC & FASC & K-means & PCA-KM & PTSC & r-PTSC & FASC & K-means & PCA-KM \\
\midrule
\multicolumn{12}{@{}l}{\textit{Maximal mean rank ($M_0=M-1$)}} \\
\multirow{4}{*}{$(2,2)$} & \multirow{2}{*}{200} & 0.0016 & \textbf{0.0009} & 0.4487 & 0.4589 & 0.4588 & 0.0001 & \textbf{0.0000} & 0.4480 & 0.4597 & 0.4596 \\
 & & (0.0202) & (0.0201) & (0.0545) & (0.0321) & (0.0319) & (0.0009) & (0.0000) & (0.0614) & (0.0317) & (0.0314) \\
\addlinespace[2pt]
 & \multirow{2}{*}{400} & 0.0002 & \textbf{0.0000} & 0.4515 & 0.4700 & 0.4700 & 0.0001 & \textbf{0.0000} & 0.4600 & 0.4698 & 0.4702 \\
 & & (0.0010) & (0.0000) & (0.0532) & (0.0232) & (0.0230) & (0.0004) & (0.0000) & (0.0404) & (0.0227) & (0.0225) \\
\addlinespace[2pt]
\multirow{4}{*}{$(2,4)$} & \multirow{2}{*}{200} & 0.0046 & \textbf{0.0038} & 0.4702 & 0.4597 & 0.4595 & 0.0002 & \textbf{0.0000} & 0.4715 & 0.4596 & 0.4597 \\
 & & (0.0425) & (0.0422) & (0.0253) & (0.0308) & (0.0315) & (0.0011) & (0.0000) & (0.0240) & (0.0290) & (0.0288) \\
\addlinespace[2pt]
 & \multirow{2}{*}{400} & 0.0005 & \textbf{0.0000} & 0.4720 & 0.4697 & 0.4698 & 0.0001 & \textbf{0.0000} & 0.4772 & 0.4726 & 0.4724 \\
 & & (0.0015) & (0.0000) & (0.0255) & (0.0238) & (0.0238) & (0.0006) & (0.0000) & (0.0197) & (0.0210) & (0.0210) \\
\addlinespace[2pt]
\multirow{4}{*}{$(4,2)$} & \multirow{2}{*}{200} & 0.0005 & \textbf{0.0000} & 0.0729 & 0.6353 & 0.6279 & 0.0002 & \textbf{0.0000} & 0.0570 & 0.6336 & 0.6264 \\
 & & (0.0020) & (0.0000) & (0.0888) & (0.0591) & (0.0602) & (0.0011) & (0.0000) & (0.0808) & (0.0615) & (0.0646) \\
\addlinespace[2pt]
 & \multirow{2}{*}{400} & 0.0003 & \textbf{0.0000} & 0.0633 & 0.6603 & 0.6584 & \textbf{0.0000} & \textbf{0.0000} & 0.0617 & 0.6562 & 0.6541 \\
 & & (0.0012) & (0.0000) & (0.0846) & (0.0563) & (0.0578) & (0.0004) & (0.0000) & (0.0865) & (0.0582) & (0.0592) \\
\addlinespace[2pt]
\multirow{4}{*}{$(4,4)$} & \multirow{2}{*}{200} & 0.0027 & \textbf{0.0004} & 0.2614 & 0.6444 & 0.6391 & 0.0004 & \textbf{0.0000} & 0.2664 & 0.6434 & 0.6353 \\
 & & (0.0085) & (0.0094) & (0.1583) & (0.0488) & (0.0521) & (0.0015) & (0.0000) & (0.1734) & (0.0511) & (0.0562) \\
\addlinespace[2pt]
 & \multirow{2}{*}{400} & 0.0007 & \textbf{0.0000} & 0.2379 & 0.6702 & 0.6700 & 0.0002 & \textbf{0.0000} & 0.2602 & 0.6657 & 0.6626 \\
 & & (0.0022) & (0.0000) & (0.1540) & (0.0431) & (0.0436) & (0.0009) & (0.0000) & (0.1797) & (0.0503) & (0.0527) \\
\midrule
\multicolumn{12}{@{}l}{\textit{Reduced mean rank ($M=4$, $M_0=2$)}} \\
\multirow{4}{*}{$(4,2)$} & \multirow{2}{*}{200} & 0.0013 & \textbf{0.0000} & 0.2609 & 0.5814 & 0.5777 & 0.0003 & \textbf{0.0000} & 0.2550 & 0.5760 & 0.5696 \\
 & & (0.0036) & (0.0000) & (0.1518) & (0.0564) & (0.0556) & (0.0014) & (0.0000) & (0.1625) & (0.0530) & (0.0495) \\
\addlinespace[2pt]
 & \multirow{2}{*}{400} & 0.0006 & \textbf{0.0000} & 0.2439 & 0.5974 & 0.5939 & 0.0001 & \textbf{0.0000} & 0.2642 & 0.5817 & 0.5796 \\
 & & (0.0019) & (0.0000) & (0.1647) & (0.0535) & (0.0510) & (0.0005) & (0.0000) & (0.1653) & (0.0418) & (0.0398) \\
\addlinespace[2pt]
\multirow{4}{*}{$(4,4)$} & \multirow{2}{*}{200} & 0.0019 & \textbf{0.0000} & 0.6005 & 0.6002 & 0.5942 & 0.0005 & \textbf{0.0000} & 0.6275 & 0.5848 & 0.5792 \\
 & & (0.0038) & (0.0000) & (0.1195) & (0.0566) & (0.0569) & (0.0016) & (0.0000) & (0.0941) & (0.0558) & (0.0539) \\
\addlinespace[2pt]
 & \multirow{2}{*}{400} & 0.0010 & \textbf{0.0000} & 0.6150 & 0.6077 & 0.6038 & 0.0002 & \textbf{0.0000} & 0.6307 & 0.5963 & 0.5962 \\
 & & (0.0021) & (0.0001) & (0.1167) & (0.0543) & (0.0527) & (0.0010) & (0.0000) & (0.1151) & (0.0512) & (0.0506) \\
\bottomrule
\end{tabular}
\end{table}

\subsection{Factor and cluster analysis under varying SNRs}\label{sec:simulation-snr}

We next vary the mean and factor strengths separately to examine their effects on factor-space recovery and clustering. We set $(n,p,M,K,M_0)=(400,400,4,2,2)$, with 100 observations per cluster. We construct the four cluster means as in \eqref{eq:simulation-square} and scale them by $\sqrt{t_M}$. For the factor loadings, we set $\bfB=\sqrt{t_Kp}\,\bfU_B$, so both loading singular values equal $\sqrt{t_Kp}$. The factor scores and idiosyncratic errors are generated as in the preceding study.

\begin{figure}[htbp]
\centering
\includegraphics[width=\linewidth]{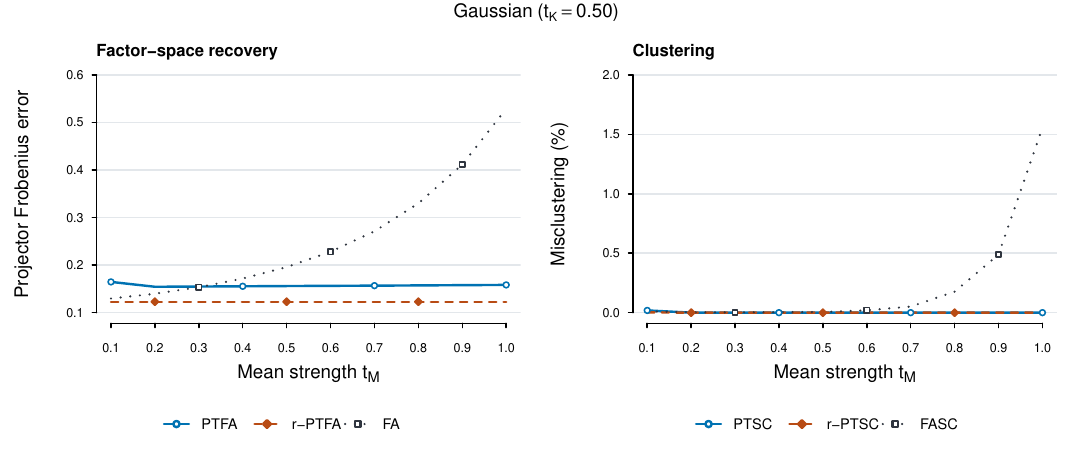}
\caption{Factor-space estimation errors (left) and misclustering proportions (right) as functions of the mean strength $t_M$ with $t_K=0.50$ under Gaussian. }
    \par\smallskip\noindent{\footnotesize\textit{Alt text:} As mean strength increases, FA factor-space error rises and the PTFA curves remain nearly flat. PTSC and refined PTSC misclustering stay near zero. FASC error rises at the upper end of the sweep.}
\label{fig_snr_tM_varies}\label{fig:simulation-snr-normal}
\end{figure}

\begin{figure}[htbp]
\centering
\includegraphics[width=\linewidth]{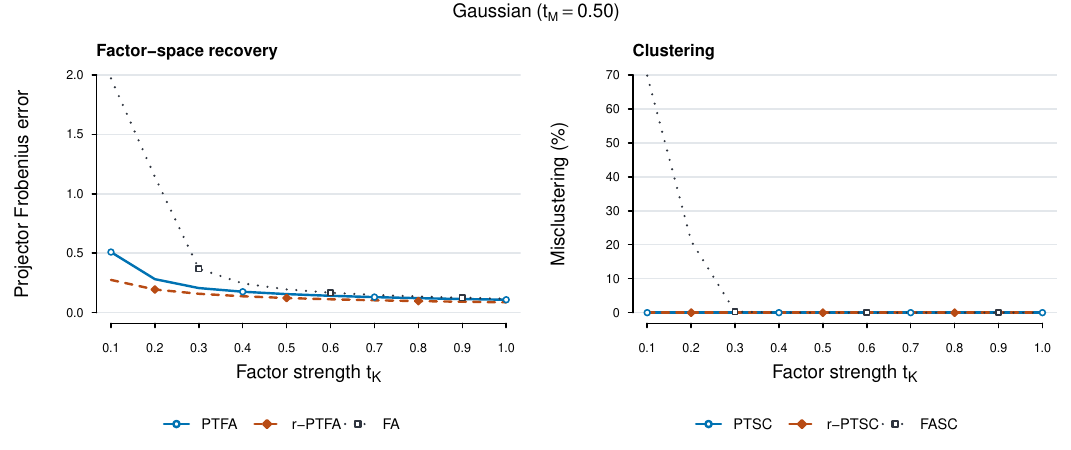}
\caption{Factor-space estimation errors (left) and misclustering proportions (right) as functions of the factor strength $t_K$ with $t_M=0.50$ under Gaussian.}
    \par\smallskip\noindent{\footnotesize\textit{Alt text:} Factor-space errors decline as factor strength increases, with refined PTFA lowest throughout. FASC misclustering drops steeply at low factor strengths. PTSC and refined PTSC stay near zero.}
\label{fig_snr_tK_varies}
\end{figure}

We first vary $t_M$ over
\[
\mathcal T=\{0.1,0.2,\ldots,1\}
\]
with $t_K=0.50$, and then vary $t_K$ over the same grid with $t_M=0.50$. 
Each setting is replicated 200 times. We estimate the working projection dimension from the sample covariance spectrum and use the same joint selection rule and threshold grid.
Figures~\ref{fig_snr_tM_varies} and~\ref{fig_snr_tK_varies} summarize the Gaussian results. The left panels show factor-space estimation errors for PTFA, r-PTFA, and FA, and the right panels show misclustering proportions for PTSC, r-PTSC, and FASC.

The left panel of Figure~\ref{fig_snr_tM_varies} compares factor-space estimation errors as $t_M$ increases with $t_K=0.50$. Refined PTFA has a lower mean factor-space error than FA at every value of $t_M$, and its advantage grows as the differences between the cluster means become larger.  In the right panel, PTSC and r-PTSC separate the groups almost perfectly from $t_M=0.10$ onward. FASC also performs well at the lower values of $t_M$, and its error increases  as $t_M$ becomes larger. On the other hand, 
the left panel of Figure~\ref{fig_snr_tK_varies} shows that all three methods estimate the factor space more accurately as $t_K$ increases. Refined PTFA has the lowest mean error at every value of $t_K$, with the largest advantage over FA at the lower factor strengths. In the right panel, r-PTSC maintains a low misclustering rate even at the weakest factor strength. FASC starts with a higher error, and the gap narrows as $t_K$ increases.
Overall, across the two experiments, our proposed method improves factor-space recovery, and the proposed clustering procedures retain the group separation as the relative strengths of the mean and factor signals change.

\subsection{Continued real data analysis on TCGA}\label{sec:tcga}

We return to the TCGA example in Section~\ref{sec-intro} to assess whether factor adjustment preserves the separation among the cancer groups. 
We estimate the total signal dimension using several spectral criteria and choose the most frequently selected value as the working projection dimension. In this case, we take $\tilde K=6$, which is selected by both the eigenvalue-ratio and growth-ratio criteria \citep{ahn2013eigenvalue}.
The benchmarks are K-means on the standardized observations and FASC.  
 Here, the FASC benchmark uses the factor rank $\widehat K$ selected by PTFA, which removes the first $\widehat K$ sample principal components and clusters on the next four scores.

To assess sensitivity to random splitting and clustering initialization, we repeat the analysis on the same TCGA dataset using 100 sets of random seeds. Table~\ref{tab:tcga-five-group} reports the mean and standard deviation of each measure across these repetitions.
  PTSC has the lowest mean misclustering error and the highest mean ARI. Refinement reduces variability across runs, with a small increase in mean misclustering error. K-means 
  also recovers the groups well on average, but is occasionally poor in some cases. The large error for FASC at the matched rank is consistent with the group information visible in the leading components in Figure~\ref{fig:tcga-intro}, since these are among the directions removed by FASC.
PTFA selects $\widehat K=4$ in all 100 runs. Overall, the PTSC partitions closely match the five cancer types, suggesting that the factor-adjusted representation retains the group structure in these data.

\begin{table}[htbp]
\centering
\caption{Clustering performance on the five-group TCGA dataset with $\tilde K=6$. Entries are means and standard deviations across 100 runs on the same dataset.}
\label{tab:tcga-five-group}
\begin{tabular}{lcc}
\toprule
Method & Misclustering error (\%) & ARI \\
\midrule
PTSC & 0.201 (0.160) & 0.9963 (0.0033) \\
r-PTSC & 0.256 (0.057) & 0.9923 (0.0017) \\
K-means & 0.713 (1.937) & 0.9839 (0.0335) \\
FASC & 65.270 (0.058) & 0.0722 (0.0011) \\
\bottomrule
\end{tabular}
\end{table}

\FloatBarrier
\begingroup
\small
\linespread{1.3}\selectfont
\setlength{\bibsep}{0.1ex}
\bibliographystyle{apalike}
\bibliography{mixture_factor_ref}

@article{carvalho2008high,
	author = {Carvalho, Carlos M and Chang, Jeffrey and Lucas, Joseph E and Nevins, Joseph R and Wang, Quanli and West, Mike},
	journal = {Journal of the American Statistical Association},
	number = {484},
	pages = {1438--1456},
	publisher = {Taylor \& Francis},
	title = {High-dimensional sparse factor modeling: applications in gene expression genomics},
	volume = {103},
	year = {2008}}

@article{fama1993common,
	author = {Fama, Eugene F and French, Kenneth R},
	journal = {Journal of Financial Economics},
	number = {1},
	pages = {3--56},
	publisher = {Elsevier},
	title = {Common risk factors in the returns on stocks and bonds},
	volume = {33},
	year = {1993}}

@article{fan2021robust,
	author = {Fan, Jianqing and Wang, Kaizheng and Zhong, Yiqiao and Zhu, Ziwei},
	journal = {Statistical Science: A Review Journal of the Institute of Mathematical Statistics},
	number = {2},
	pages = {303},
	title = {Robust high dimensional factor models with applications to statistical machine learning},
	volume = {36},
	year = {2021}}

@article{baek2009mixtures,
	author = {Baek, Jangsun and McLachlan, Geoffrey J and Flack, Lloyd K},
	journal = {IEEE Transactions on Pattern Analysis and Machine Intelligence},
	number = {7},
	pages = {1298--1309},
	publisher = {IEEE},
	title = {Mixtures of factor analyzers with common factor loadings: Applications to the clustering and visualization of high-dimensional data},
	volume = {32},
	year = {2009}}

@article{murphy2020infinite,
	author = {Murphy, Keefe and Viroli, Cinzia and Gormley, Isobel Claire},
	journal = {Bayesian Analysis},
	number = {3},
	pages = {937--963},
	title = {Infinite mixtures of infinite factor analysers},
	volume = {15},
	year = {2020}}

@article{benaych2012singular,
	author = {Benaych-Georges, Florent and Nadakuditi, Raj Rao},
	journal = {Journal of Multivariate Analysis},
	pages = {120--135},
	publisher = {Elsevier},
	title = {The singular values and vectors of low rank perturbations of large rectangular random matrices},
	volume = {111},
	year = {2012}}

@article{bai2013principal,
	author = {Bai, Jushan and Ng, Serena},
	journal = {Journal of Econometrics},
	number = {1},
	pages = {18--29},
	publisher = {Elsevier},
	title = {Principal components estimation and identification of static factors},
	volume = {176},
	year = {2013}}

@article{tang2024factor,
	archiveprefix = {arXiv},
	author = {Shange Tang and Soham Jana and Jianqing Fan},
	eprint = {2408.12564},
	primaryclass = {math.ST},
	title = {Factor Adjusted Spectral Clustering for Mixture Models},
	year = {2024},
	journal = {arXiv preprint arXiv:2408.12564}
	}

@article{zhang2024leave,
	author = {Zhang, Anderson Y and Zhou, Harrison Y},
	journal = {The Annals of Statistics},
	number = {5},
	pages = {2004--2033},
	publisher = {Institute of Mathematical Statistics},
	title = {Leave-one-out singular subspace perturbation analysis for spectral clustering},
	volume = {52},
	year = {2024}}

@article{loffler2021optimality,
	author = {L{\"o}ffler, Matthias and Zhang, Anderson Y and Zhou, Harrison H},
	journal = {The Annals of Statistics},
	number = {5},
	pages = {2506--2530},
	publisher = {Institute of Mathematical Statistics},
	title = {Optimality of spectral clustering in the Gaussian mixture model},
	volume = {49},
	year = {2021}}

@article{han2023eigen,
	author = {Han, Xiao and Tong, Xin and Fan, Yingying},
	journal = {Journal of the American Statistical Association},
	number = {541},
	pages = {109--121},
	publisher = {Taylor \& Francis},
	title = {Eigen selection in spectral clustering: a theory-guided practice},
	volume = {118},
	year = {2023}}

@article{cai2019chime,
	author = {Cai, T Tony and Ma, Jing and Zhang, Linjun},
	journal = {The Annals of Statistics},
	number = {3},
	pages = {1234--1267},
	publisher = {Institute of Mathematical Statistics},
	title = {CHIME: Clustering of high-dimensional Gaussian mixtures with EM algorithm and its optimality},
	volume = {47},
	year = {2019}}

@article{ahn2013eigenvalue,
	author = {Ahn, Seung C and Horenstein, Alex R},
	journal = {Econometrica},
	number = {3},
	pages = {1203--1227},
	publisher = {Wiley Online Library},
	title = {Eigenvalue ratio test for the number of factors},
	volume = {81},
	year = {2013}}

@article{bai2018consistency,
	author = {Bai, Zhidong and Choi, Kwok Pui and Fujikoshi, Yasunori},
	journal = {The Annals of Statistics},
	number = {3},
	pages = {1050--1076},
	publisher = {JSTOR},
	title = {Consistency of AIC and BIC in estimating the number of significant components in high-dimensional principal component analysis},
	volume = {46},
	year = {2018}}

@book{baiSpectralAnalysisLarge2010,
	author = {Bai, Zhidong and Silverstein, Jack W.},
	googlebooks = {WGIfswEACAAJ},
	isbn = {978-1-4419-0662-5},
	language = {en},
	month = apr,
	publisher = {Springer},
	title = {Spectral {{Analysis}} of {{Large Dimensional Random Matrices}}},
	year = {2010}}

@article{johnstoneDistributionLargestEigenvalue2001,
	author = {Johnstone, Iain M.},
	doi = {10.1214/aos/1009210544},
	issn = {0090-5364, 2168-8966},
	journal = {The Annals of Statistics},
	number = {2},
	pages = {295--327},
	publisher = {Institute of Mathematical Statistics},
	title = {On the Distribution of the Largest Eigenvalue in Principal Components Analysis},
	urldate = {2021-08-31},
	volume = {29},
	year = {2001}}

@article{baik2006eigenvalues,
	author = {Baik, Jinho and Silverstein, Jack W},
	journal = {Journal of Multivariate Analysis},
	number = {6},
	pages = {1382--1408},
	publisher = {Elsevier},
	title = {Eigenvalues of large sample covariance matrices of spiked population models},
	volume = {97},
	year = {2006}}

@article{fan2022asymptotic,
	author = {Fan, Jianqing and Fan, Yingying and Han, Xiao and Lv, Jinchi},
	journal = {Journal of the American Statistical Association},
	number = {538},
	pages = {996--1009},
	publisher = {Taylor \& Francis},
	title = {Asymptotic theory of eigenvectors for random matrices with diverging spikes},
	volume = {117},
	year = {2022}}

@article{cai2020limiting,
	author = {Cai, T Tony and Han, Xiao and Pan, Guangming},
	journal = {The Annals of Statistics},
	number = {3},
	pages = {1255--1280},
	title = {Limiting laws for divergent spiked eigenvalues and largest nonspiked eigenvalue of sample covariance matrices},
	volume = {48},
	year = {2020}}

@article{zhang2025estimating,
	author = {Zhang, Bo and Zhang, ZhiXiang and Pan, Guangming},
	journal = {Biometrika},
	pages = {asaf092},
	publisher = {Oxford University Press},
	title = {Estimating the number of significant components in high-dimensional PCA},
	year = {2025}}

@article{zhang2024factor,
	author = {Zhang, Bo and Pan, Guangming and Yao, Qiwei and Zhou, Wang},
	journal = {Journal of the American Statistical Association},
	number = {546},
	pages = {1252--1263},
	publisher = {Taylor \& Francis},
	title = {Factor modeling for clustering high-dimensional time series},
	volume = {119},
	year = {2024}}

@article{lam2011estimation,
	author = {Lam, Clifford and Yao, Qiwei and Bathia, Neil},
	journal = {Biometrika},
	number = {4},
	pages = {901--918},
	publisher = {Oxford University Press},
	title = {Estimation of latent factors for high-dimensional time series},
	volume = {98},
	year = {2011}}

@article{he2024subgroup,
	author = {He, Yong and Liu, Dong and Wang, Fuxin and Zhang, Mingjuan and Zhou, Wen-Xin},
	journal = {arXiv preprint arXiv:2407.00882},
	title = {Subgroup Identification with Latent Factor Structure},
	year = {2024}}

@misc{fiorini2016rnaseq,
  author = {Fiorini, Samuele},
  title = {Gene Expression Cancer {RNA-Seq}},
  year = {2016},
  howpublished = {UCI Machine Learning Repository},
  note = {Dataset. \url{https://doi.org/10.24432/C5R88H}},
  doi = {10.24432/C5R88H}
}

@article{fan2013large,
	author = {Fan, Jianqing and Liao, Yuan and Mincheva, Martina},
	journal = {Journal of the Royal Statistical Society Series B: Statistical Methodology},
	number = {4},
	pages = {603--680},
	publisher = {Oxford University Press},
	title = {Large covariance estimation by thresholding principal orthogonal complements},
	volume = {75},
	year = {2013}}

@article{Tarekegn2020CV,
author = {Tarekegn, Adane Nega and Michalak, Krzysztof and Giacobini, Mario},
title = {Cross-Validation Approach to Evaluate Clustering Algorithms: An Experimental Study Using Multi-Label Datasets},
year = {2020},
issue_date = {Sep 2020},
publisher = {Springer-Verlag},
address = {Berlin, Heidelberg},
volume = {1},
number = {5},
journal = {SN Computer Science},
month = aug,
numpages = {9},
note = {\url{https://doi.org/10.1007/s42979-020-00283-z}}
}
\endgroup

\end{document}